\documentclass[11pt]{article}
\usepackage[a4paper,margin=2.4cm]{geometry}
\usepackage{amsmath,amssymb,amsthm,mathtools}
\usepackage[numbers,super,sort&compress]{natbib}
\usepackage{titlesec,enumitem,array,booktabs}
\usepackage[hyperfootnotes=false,colorlinks=true,linkcolor={[rgb]{0,0,0.5}},citecolor={[rgb]{0,0,0.5}},urlcolor={[rgb]{0,0,0.5}}]{hyperref}
\renewcommand{\thesection}{\Roman{section}}
\renewcommand{\thesubsection}{\Alph{subsection}}
\titleformat{\section}{\normalfont\small\bfseries\filcenter}{\thesection.}{0.6em}{\MakeUppercase}
\titleformat{\subsection}{\normalfont\small\bfseries}{\thesubsection.}{0.5em}{}
\titlespacing*{\section}{0pt}{14pt}{6pt}
\titlespacing*{\subsection}{0pt}{10pt}{4pt}
\setlist{itemsep=1pt,topsep=3pt}

\newtheorem{theorem}{Theorem}
\newtheorem{proposition}{Proposition}
\newtheorem{lemma}{Lemma}
\newtheorem{corollary}{Corollary}
\theoremstyle{definition}
\newtheorem{definition}{Definition}
\newtheorem{assumption}{Assumption}
\newtheorem{example}{Example}
\theoremstyle{remark}

\newcommand{\dd}{\mathrm{d}}
\newcommand{\R}{\mathbb{R}}
\newcommand{\E}{\mathcal{E}}
\newcommand{\F}{\mathcal{F}}
\newcommand{\Q}{\mathcal{Q}}
\newcommand{\D}{\mathcal{D}}
\newcommand{\Hc}{\mathcal{H}}
\newcommand{\Lc}{\mathcal{L}}

\newcommand{\Cc}{\mathcal{C}}
\newcommand{\Fo}{\mathsf{F}}
\newcommand{\lab}{\mathrm{lab}}
\newcommand{\phys}{\mathrm{phys}}
\newcommand{\hor}{\mathrm{hor}}
\newcommand{\ver}{\mathrm{ver}}

\newcommand{\mc}{\mathrm{mc}}
\newcommand{\nc}{\mathrm{nc}}
\newcommand{\kin}{\mathrm{kin}}
\newcommand{\refv}{\mathrm{ref}}
\newcommand{\avg}[1]{\langle #1\rangle}
\newcommand{\pb}[2]{\{#1,#2\}}
\newcommand{\rr}{\mathbf r}
\newcommand{\pp}{\mathbf p}
\newcommand{\rref}{\mathbf{r}^{\circ}}
\newcommand{\pref}{\mathbf{p}^{\circ}}
\newcommand{\what}{\hat\omega}
\newcommand{\xhat}{\hat\xi}
\newcommand{\onlinecite}[1]{\citenum{#1}}

\begin{document}
\begin{center}
{\large\bfseries Microscopic Explication for gauge-theoretic formulations of Thermodynamics}\\[10pt]
Ripunjay Dwivedi\textsuperscript{a)}\\[2pt]
{\small\itshape Faculty of Philosophy, University of Oxford, Oxford, United Kingdom}\\[2pt]
\end{center}
{\let\thefootnote\relax\footnotetext{\textsuperscript{a)}Electronic mail: ripunjay.dwivedi@pmb.ox.ac.uk}}

\begin{abstract}
\noindent  Roberts~\citep{RobertsHeatGauge} has presented classical thermodynamics as a gauge theory, with heat as an Ehresmann connection on a one-dimensional fibre bundle over work configurations, and flatness characterising equilibrium. There, the geometric structure is postulated. In this paper, I construct it from classical Hamiltonian mechanics without assuming a probability measure. Given symplectic phase spaces, Hamiltonians, and force observables indexed by work configurations, consistent macroscopic force assignments are given by a probability measure, and canonical comparison independence, absolute continuity, and ergodicity select the microcanonical ensemble at regular energies. Under regularity, Roberts's postulates become theorems: the macroscopic bundle is flat and globally trivialised by its adiabatic hypersurfaces, with zero geometric entropy even when the microscopic bundle has monodromy. In contrast, other invariant measures can lead to curved connections and the second law is not a consequence of either the dynamics or the geometry: Kelvin's principle follows from passive initial preparation and fails for the time-reversed preparation of any process with positive mean work. 
\end{abstract}

\section{Introduction}

In \emph{Heat as Gauge}, Roberts has suggested that classical thermodynamics may be interpreted as a gauge theory~\cite{RobertsHeatGauge}. He starts with a manifold $M$ of \emph{work configurations} with local coordinates $(V_1,\dots,V_m)$. A fibre bundle $\pi : P \to M$ is defined over $M$ with a one-dimensional fibre. Work is given by a semi-basic one-form on $P$, $\omega=-\sum_iP_i\,\dd V_i$, where the $P_i$ are generalised pressures. Heat is given by a one-form $\xi$ on $P$ with $\ker \xi\cap\ker \pi_*=\{0\}$. By conservation of energy, we have $\dd(\omega + \xi) = 0$, hence there exists locally an energy function $U$ on $P$ satisfying $\dd U = \omega + \xi$. The one-dimensional fibres and the condition on $\xi$ then imply that the adiabatic distribution $H=\ker\xi$ is an Ehresmann connection on $P$. This connection is flat if and only if, locally on $P$, we have $\xi = T \, \dd S$, where $T>0$ denotes the temperature and $S$ the entropy (his Theorem~1). When the bundle is augmented to a principal $(\R,+)$-bundle, with action preserving $H$, the temperature is instead fixed by the action, through $T=\xi(\zeta)$ for the fundamental vector field $\zeta$ of the action, without any assumption of flatness, and the connection is principal with connection form $\alpha=\xi/T$. The curvature $\dd\alpha$ of this connection is related to the geometric form of the Clausius inequality. When $M$ is not simply connected, there can be a thermal analogue of the Aharonov--Bohm effect, which he calls \emph{geometric entropy}.

Roberts uses hidden degrees of freedom to motivate his structure. Energy that is not explicitly accounted for as work is incorporated into a single parameter along the fibre. In this formalism, the bundle, fibre dimension, condition on $\xi$, and the flatness characterising equilibrium are all postulated. This paper investigates whether they can be supplied from the underlying Hamiltonian mechanics.

We start with a collection of Gibbsian systems (Definition~\ref{def:gibbs}), indexed by $V\in M$, each with its phase space, Hamiltonian, and observables, but with no probability measure. 
Macroscopic states can be identified with the equivalence classes of microstates that have the same energy and work configuration, and can represent, for example, states of a gas in a container of volume $V$ or of spins in a magnetic field $B$.

Attaching to each $V$ its phase space gives a microscopic bundle $\Pi:\E\to M$. To compare microstates across different work configurations $V$, one needs a \emph{comparison}---a connection that specifies what it means to hold a microstate fixed as external parameters such as volume or magnetic field change. Any consistent rule for assigning macroscopic values to the force observables is given by a probability measure, an \emph{ensemble} (Sec.~\ref{sec:ens}). Requiring the averaged work of an ensemble of bounded energy to be independent of every comparison in a canonical class is equivalent to the ensemble being \emph{stationary}, meaning invariant under the internal Hamiltonian \textit{flow} while the macroscopic controls are held fixed. Roberts's bundle is the energy quotient of $\E$, the space of these equivalence classes. If we assume comparison independence, absolute continuity, and ergodicity, together with a regularity condition at critical energies, then the ensemble is microcanonical; Roberts's work form is given by the macroscopic values of the force observables; and Helmholtz's identity yields Roberts's flatness.

In Sections~\ref{sec:models-def}--\ref{sec:roberts}, we build the microscopic bundle and its first law, and then Roberts's bundle. We show that any consistent rule for assigning macroscopic force values is given by a microscopic probability measure (the ensemble), select the microcanonical measure, and thereby derive both Roberts's postulates and Jauch's law globally. In Sections~\ref{sec:curv}--\ref{sec:second}, we look at limits of this construction. We find the curvature of invariant non-microcanonical ensembles, show the absence of geometric entropy even when $\E$ has monodromy, and show that Kelvin's principle is not derivable from the dynamics alone, but follows from an assumption on the initial preparations of the system (passivity). Lastly, in Section~\ref{sec:models}, we describe examples within our framework of a gas of confined particles, for which spatial comparison maps are necessary, and of a classical paramagnet, for which the bundle is already a product and no nontrivial comparison maps are needed.

The phase-volume identities we use are classical, developed by Helmholtz, Boltzmann, Hertz, and Gibbs~\cite{Helmholtz1884,Boltzmann1885,Hertz1910,Gibbs1902}. A modern explanation of the generalised Helmholtz theorem can be found in Campisi~\cite{Campisi2005}. He also showed~\cite{Campisi2015} that requiring $\xi$ to admit an integrating factor, that is, $\xi/T$ exact for some temperature $T>0$, fixes the entropy only up to a strictly increasing function of the phase volume $\Gamma$, the Liouville volume of the set of microstates with energy at most $U$.
 With one degree of freedom, Jarzynski identified the energy derivative at fixed phase volume with the shell-averaged parameter derivative of the Hamiltonian~\cite{Jarzynski2013}. He also showed that classical parallel transport can be anholonomic~\cite{Jarzynski1995}.

\section{Gibbsian systems over work configurations}\label{sec:models-def}

\subsection{Gibbsian systems}

\begin{definition}[Gibbsian system]\label{def:gibbs}
A \emph{Gibbsian system} is a tuple $(\F,\Omega,h,\Fo)$ consisting of
\begin{enumerate}[label=(\alph*),leftmargin=2em]
\item a \emph{phase space} $(\F,\Omega)$, a connected symplectic manifold of dimension $2n$, $n\ge1$, whose points $z$ are the \emph{microstates};
\item a \emph{Hamiltonian} $h\in C^\infty(\F)$;
\item a finite family $\Fo=(\Fo_1,\dots,\Fo_k)$, $k\ge1$, of \emph{observables}, smooth real functions on $\F$.
\end{enumerate}
\end{definition}

We denote the \emph{Liouville measure} on a phase space by $\lambda=\Omega^n/n!$, and the Hamiltonian vector field of a function $f$ by $X_f$, defined by $\iota_{X_f}\Omega=\dd f$; with $\Omega=\sum_j\dd q_j\wedge\dd p_j$ in canonical coordinates, Hamilton's equations then read $\dot z=X_h(z)$. The \emph{Poisson bracket} of $g$ and $f$ is given by $\pb gf:=X_fg$. Let $\Psi_t$ be the (local) \emph{flow} of $h$, preserving both $h$ and $\lambda$.

While Gibbs's own notion of a statistical system also includes an ensemble, a probability density over phase space~\cite{Gibbs1902}, we do not include one here. Instead, Section~\ref{sec:ens} proves that any linear, positive, normalised rule assigning macroscopic values to observables on an \textit{energy shell} is given by integration with respect to a probability measure on that \textit{energy shell}.

\subsection{Families over work configurations}

Thermodynamics requires a family of Gibbsian systems indexed by work configurations, and a method of comparing their phase spaces.

\begin{definition}[Hamiltonian thermodynamic model]\label{def:model}
Let $M$ be a smooth connected manifold of dimension $m\ge1$, the space of \emph{work configurations}, with local coordinates $V=(V_1,\dots,V_m)$. A \emph{Hamiltonian thermodynamic model} over $M$ consists of the following.\footnote{To aid visualisation, the reader may think of $V$ as the shapes of boxes containing a gas, and the negatives $-\Fo_i$ of the observables as the generalised forces the gas exerts on their walls. This model is discussed in more detail in Section~\ref{sec:models}.}$^{,}$\footnote{I thank Bryan Roberts for the insight that the construction is more general if it does not rely on confining walls. Thanks to it, the theory now covers general observables like those related to magnetic and other types of fields.}

\begin{enumerate}[label=(G\arabic*),leftmargin=2.6em]

    \item\label{G1} \emph{Bundle of phase spaces.} A fibre bundle $\Pi:\E\to M$ where each fibre $\F_V=\Pi^{-1}(V)$ is a connected symplectic manifold $(\F_V,\Omega_V)$. Every point of $M$ has a neighbourhood $\mathcal N$ and a local trivialisation $\Xi:\mathcal N\times\F\to\Pi^{-1}(\mathcal N)$, where $\F$ is a fixed symplectic manifold, called the \emph{reference phase space}, such that each map $\Xi_V=\Xi(V,\cdot):\F\to\F_V$ is a symplectomorphism. For two such trivialisations $\Xi,\Xi'$ over $\mathcal N$ and $\mathcal N'$, with transition maps $\varphi_V=\Xi_V^{-1}\circ\Xi'_V$ for $V\in\mathcal N\cap\mathcal N'$, the velocity fields $(\partial_{V_i}\varphi_V)\circ\varphi_V^{-1}$ are Hamiltonian vector fields on $\F$, generated by functions that are smooth jointly in $V$ and the point of $\F$.

    \item\label{G2} \emph{Proper energy.} A smooth function $h$ on $\E$, where each restriction $h_V=h|_{\F_V}$ is a non-constant Hamiltonian, such that the \emph{energy map} $\varepsilon=(\Pi,h):\E\to M\times\R$ has compact preimages $\varepsilon^{-1}(K\times(-\infty,U])$ for every compact $K\subset M$ and every $U\in\R$; in particular, $\varepsilon$ is proper.

    \item\label{G3} \emph{Driven dynamics and force observables.} A Hamiltonian connection $\Hc^\phys$ on $\Pi$ (Definition~\ref{def:ham}), called the \emph{physical connection}, with horizontal lifts $Z^\phys_i$ of the coordinate fields $\partial_{V_i}$ of a coordinate chart. A \emph{protocol}, a curve $t\mapsto V(t)$ in $M$, moves microstates along
    \begin{equation}\label{eq:driven}
        \dot z=\sum_i\dot V_i\,Z^\phys_i(z)+X_{h_{V(t)}}(z),
    \end{equation}
    and this \emph{driven flow} is assumed to exist for the initial points considered. The \emph{force observables} are the functions $\Fo_i:=Z^\phys_i(h)$ on the part of $\E$ over the chart, where $i=1,\dots,m$; globally, they are the components of the semi-basic one-form $\dd h\circ\hor^\phys$, where $\hor^\phys$ is the horizontal projection of $\Hc^\phys$.
\end{enumerate}
\end{definition}

The Gibbsian system associated to $V$ is defined as $(\F_V,\Omega_V,h_V,\Fo_V)$ with $\Fo_V=(\Fo_1,\dots,\Fo_m)|_{\F_V}$. The observable quantities associated with the work coordinates are minus the generalised forces that the system exerts on its controls, that is, the generalised forces that the controls exert on the system; minus their macroscopic values are Roberts's pressures (Definition~\ref{def:macro}). If we consider a gas in different chambers, $\Hc^\phys$ is the laboratory connection, and $-\Fo_i$ are the generalised forces the gas exerts on the chamber walls. If the system is spins in a magnetic field $B$, then $\E=M\times\F$, $\Hc^\phys$ is the product connection, and $\Fo=\partial_Bh$ is minus the magnetisation. Condition~\ref{G3} implies that energy changes only through the forces: along Eq.~\eqref{eq:driven}, $\dd h(\dot z)=\sum_i\dot V_i\,\Fo_i$, since $X_hh=0$. Let $\lambda_V$ denote the Liouville measure of $\F_V$, and let $\Psi_t$ be the flow of $h_V$ for a fixed value of $V$.

\begin{lemma}\label{lem:basic}

If \ref{G1} and \ref{G2} are satisfied, then any sublevel set of the form $\{h_V\le U\}$ is compact. Consequently, the \emph{ground energy} $U_{\min}(V)=\min h_V$ exists and varies continuously with $V$. Also, the \emph{phase volume} given by $\Gamma(V, U):=\lambda_V\{h_V\le U\}$ is finite, and the flow $\Psi_t$ is complete. The total volume $\lambda_V(\F_V)$ is independent of $V$.

\end{lemma}

\begin{proof}

$\{h_V\le U\}=\varepsilon^{-1}(\{V\}\times(-\infty, U])$ is compact by~\ref{G2}, with $K=\{V\}$, and it is nonempty for large $U$, hence the minimum exists. For the continuity of $U_{\min}$, take a local trivialisation (later, referred to as \emph{reference frame}) $\Xi$ over $\mathcal N\ni V$, a compact neighbourhood $K\subset\mathcal N$ of $V$, a point $y_0\in\F$, and $c=\max_{V'\in K}h(\Xi(V',y_0))$. The set $C$ of points $y\in\F$ with $h(\Xi(V',y))\le c$ for some $V'\in K$ is compact, being the projection to $\F$ of the compact set $\Xi^{-1}\bigl(\varepsilon^{-1}(K\times(-\infty,c])\bigr)$. For every $V'\in K$, the minimum of $h_{V'}$ is at most $c$, so it is attained at a point of $\Xi_{V'}(C)$, and $U_{\min}(V')=\min_{y\in C}h(\Xi(V',y))$. The minimum of a jointly continuous function over a fixed compact set is continuous. Since each trajectory of $\Psi_t$ conserves $h_V$ and so stays in a compact sublevel set, the flow is complete. Since each $\Xi_V$ is a symplectomorphism from the same reference phase space $\F$, it preserves Liouville measure, and the volume of the fibre is independent of $V$.
\end{proof}

Let $\lambda(\F)\in(0,\infty]$ be the common total volume of the fibres, and $U_{\max}(V)=\sup h_V\in(U_{\min}(V),\infty]$ be the \emph{top energy}; the strict inequality holds because $h_V$ is not constant.

\subsection{Reference frames and Hamiltonian connections}

A local trivialisation $\Xi$ as in~\ref{G1} is a \emph{reference frame} over $\mathcal N$. It identifies every $\F_V$, $V\in\mathcal N$, with the reference phase space $\F$. In a frame, an observable $A$ on $\Pi^{-1}(\mathcal N)$ is represented by the function $A^{\Xi}(V,y)=A(\Xi(V,y))$ of $V\in\mathcal N$ and $y\in\F$.

Two frames over $\mathcal N$ differ by symplectomorphisms $\varphi_V=\Xi_V^{-1}\circ\Xi'_V$ of $\F$, and representatives transform by composition,
\begin{equation}\label{eq:framechange}
A^{\Xi'}(V,\cdot)=A^{\Xi}(V,\cdot)\circ\varphi_V .
\end{equation}
Assertions about the values that observables take, for example, the set of microstates corresponding to a given energy or the Liouville volume of a sublevel set, are therefore independent of the frame. Assertions concerning which microstate at $V$ corresponds to which microstate at $V'$, however, are dependent on the frame used. Such a correspondence requires a connection, which we call a \emph{comparison}.

\begin{definition}\label{def:ham}
An Ehresmann connection $\Hc$ on $\Pi$ is \emph{Hamiltonian} if, in any reference frame $\Xi$, its horizontal lifts of $\partial_{V_i}$ are $Z_i=Z^\Xi_i+X_{G_i}$ for smooth functions $G_i$ on $\Pi^{-1}(\mathcal N)$, the \emph{generators}. Here, $Z^\Xi_i=\Xi_*\partial_{V_i}$ are the lifts of the \emph{frame connection}, whose horizontal leaves are the sets $\Xi(\mathcal N\times\{y\})$, and $X_{G_i}$ is the fibrewise Hamiltonian vector field of $G_i$.
\end{definition}

By~\ref{G1}, whether a connection is Hamiltonian does not depend on the frame, although its generators do, as $Z^{\Xi}_i-Z^{\Xi'}_i$ is a Hamiltonian vector field. Every frame connection is Hamiltonian, and so is any convex combination of Hamiltonian connections glued by a partition of unity $\{\chi_\alpha\}$ on $M$, since the fibrewise Hamiltonian vector field of $\chi_\alpha G$ is $\chi_\alpha X_G$ when $\chi_\alpha$ depends on $V$ alone. The parallel transport of a Hamiltonian connection, where it exists, acts by symplectomorphisms of the fibres, and so preserves the Liouville measure.
This is why we restrict to them: comparing two phase spaces should respect their phase-space structure, whereas a general vertical shift of the lift would not.

A connection is \emph{complete} if each curve in $M$ has a horizontal lift through each point of the fibre over its initial point. A complete connection makes a submersion a bundle, and there exists at least one for any bundle~\cite{Ehresmann1950,delHoyo2016}.  The choice of Hamiltonian connection is the \emph{comparison freedom}. It is not a gauge transformation of a fixed connection, as fibre-preserving automorphisms carry flat connections to flat ones, whereas curved Hamiltonian connections exist for $m\ge2$ (Proposition~\ref{prop:microcurv}). The physical connection need not be complete; for chambers it is not, and still the driven flow~\eqref{eq:driven} exists because the walls repel (Sec.~\ref{sec:chambers}).

\subsection{Macroscopic states as equivalence classes}\label{sec:classes}

The macroscopic variables are the work configuration $V$ and the energy $U$. On a microstate $z$, they are the values $\Pi(z)$ and $h(z)$ of two observables. Call microstates $z,z'\in\E$ \emph{macroscopically equivalent}, $z\sim z'$, if $\Pi(z)=\Pi(z')$ and $h(z)=h(z')$. The class of microstates over $V$ with energy $U$ is the \emph{energy shell}
\begin{equation}
\Lc_V(U)=h_V^{-1}(U)\subset\F_V ,
\end{equation}
which is compact, by Lemma~\ref{lem:basic}, and is invariant under $\Psi_t$. The energy map $\varepsilon$ induces a homeomorphism from the quotient $\E/{\sim}$ onto its image in $M\times\R$, since $\varepsilon$ is proper and hence closed. The \emph{macroscopic state space} is the subset
\begin{equation}
P=\{(V,U):U_{\min}(V)<U<U_{\max}(V)\}
\end{equation}
of this image, with the projection $\pi:P\to M$, $(V,U)\mapsto V$. It lies in the image because each $\F_V$ is connected, so $h_V$ takes every value between $U_{\min}(V)$ and $U_{\max}(V)$, and it is open because $U_{\min}$ is continuous and $U_{\max}$ is lower semicontinuous. Let $O\subset P$ be an open set of points $(V,U)$ at which $U$ is a regular value of $h_V$. Then $\varepsilon$ restricted to the saturated set $\varepsilon^{-1}(O)$ is a proper surjective submersion onto $O$. Then, by Ehresmann's fibration theorem, the equivalence classes over any connected subset of $O$ are all diffeomorphic to one another. In a reference frame, they appear as one fixed manifold carried along with $(V, U)$. At interior critical energies, the class can change type; the regularity assumption in Sec.~\ref{sec:ens} controls both these points and the limits at $U_{\min}$ and $U_{\max}$.

In each class, energy is constant by construction. The force observables $\Fo_i$, on the other hand, vary across the energy shell. The microscopic work, in the physical connection, done by a small change of the control variables $\delta V$ is $\sum_i\delta V_i\,\Fo_i(z)$ (Theorem~\ref{thm:micro}); in another Hamiltonian connection it is $\sum_i\delta V_i\,(\Fo_i+\pb h{G_i})(z)$. Either way, it depends on the microstate and so is not a function of the class alone. Therefore, defining a macroscopic work form on $P$ would require choosing a value for each force observable on each class. In Section~\ref{sec:ens} we show that any reasonable way of doing this yields a probability measure on each class, and, under stated conditions, the microcanonical one.

Finer macroscopic descriptions require more observables. Let $V$ be the work configurations, let $O = (h, O_2, \dots, O_r)$ be functionally independent first integrals, with $r\ge2$, and let the macroscopic variables be $V$ together with the values of $O$. The joint level sets are the classes, and the fibres of the space of classes over $M$ have dimension $r$.\footnote{For a more detailed account of Microcanonical thermodynamics with additional first integrals, refer to Rugh~\cite{Rugh2001}.} By Corollary~\ref{cor:limits}(c), no single heat form then defines a connection. We choose to use $O=h$.

\section{Work and heat on the microscopic bundle}\label{sec:micro}

\begin{theorem}[Microscopic first law]\label{thm:micro}
Let $\Hc$ be any Ehresmann connection on $\Pi$, with horizontal and vertical projections $\hor$ and $\ver$. Then
\begin{equation}\label{eq:microsplit}
\dd h=\what+\xhat,\qquad \what=\dd h\circ\hor,\qquad \xhat=\dd h\circ\ver,
\end{equation}
is the unique decomposition of $\dd h$ into a semi-basic form $\what$ (called the \emph{microscopic work form}) and a form $\xhat$ which is zero on $\Hc$ (called the \emph{microscopic heat form}). In coordinates, $\what=-\sum_i\hat{P}_i\,\Pi^*\dd V_i$ with \emph{microscopic generalised pressures} $\hat{P}_i=-Z_i(h)$, where $Z_i$ are the horizontal lifts of $\partial_{V_i}$. For a Hamiltonian connection with $Z_i=Z^\phys_i+X_{G_i}$, where the $G_i$ are now generators relative to the physical connection,
\begin{equation}\label{eq:Phat}
\hat P_i=-\Fo_i-\pb h{G_i}.
\end{equation}
Along a solution of Eq.~\eqref{eq:driven},
\begin{equation}\label{eq:onshell}
\frac{\dd h}{\dd t}=\sum_i\dot V_i\,\Fo_i,\qquad \xhat(\dot z)=-\sum_i\dot V_i\,\pb h{G_i}.
\end{equation}
\end{theorem}
\begin{proof}
As $T\E=\Hc\oplus\ker{\Pi_*}$, each covector decomposes uniquely into a component annihilating $\ker{\Pi_*}$ and a component annihilating $\Hc$. These components are respectively $\dd h\circ\hor$ and $\dd h\circ\ver$. Let $Y$ be any vector. Then $\hor(Y)=\sum_i{(\Pi^*\dd V_i)}(Y)\,Z_i$, so $\what(Y)=\sum_iZ_i(h)\,{(\Pi^*\dd V_i)}(Y)$. For $Z_i=Z^\phys_i+X_{G_i}$, $Z_i(h)=\Fo_i+\pb h{G_i}$. A trajectory of Eq.~\eqref{eq:driven} has tangent $\dot z=\sum_i\dot V_iZ^\phys_i+X_h$, and $\dd h(X_h)=0$. So, $\dd h(\dot z)=\sum_i\dot V_i\Fo_i$, and $\what(\dot z)=\sum_i\dot V_iZ_i(h)$. Their difference is $\xhat(\dot z)$.
\end{proof}

Equation~\eqref{eq:microsplit} is simply a consequence of the pointwise splitting $T\E=\Hc\oplus\ker\Pi_*$, that is, of linear algebra on each tangent space, independent of any probability and dynamics.
Only after taking an ensemble average does $\xhat$ begin to behave as heat. In the physical connection, a conservative trajectory carries no microscopic heat, as in stochastic energetics~\cite{Sekimoto1998, Jarzynski1997}. Another connection records a drag term $-\sum_i\dot V_i\pb h{G_i}$ in the heat. In Section~\ref{sec:ens}, we discuss the conditions under which this term vanishes on average.

\begin{proposition}[Microscopic curvature]\label{prop:microcurv}
In a reference frame, let $Z_i=Z^\Xi_i+X_{G_i}$. The curvature $\Omega^{\Hc}(Z_i,Z_j)=-\ver[Z_i,Z_j]$, evaluated on the horizontal lifts, is
\begin{equation}
\Omega^{\Hc}(Z_i,Z_j)=-X_{K_{ij}},\qquad K_{ij}=Z^\Xi_iG_j-Z^\Xi_jG_i+\pb{G_j}{G_i}.
\end{equation}
It vanishes exactly when each $K_{ij}$ is constant on fibres. Frame connections are flat.
\end{proposition}
\begin{proof}
$[Z_i,Z_j]$ is vertical because $\Pi_*[Z_i,Z_j]=[\partial_{V_i},\partial_{V_j}]=0$. The fields $Z^\Xi_i$ commute and preserve the symplectic forms, so $[Z^\Xi_i,X_G]=X_{Z^\Xi_iG}$. The Jacobi identity gives $[X_f,X_g]=X_{\pb gf}$ for functions $f,g$. Expanding the bracket gives $[Z_i,Z_j]=X_{K_{ij}}$. A Hamiltonian vector field vanishes exactly when its function has zero fibre differential, and the fibres are connected.
\end{proof}

\section{From observables to ensembles}\label{sec:ens}

\subsection{Macroscopic values are measures}

Let $(V,U)\in P$ and write $\Lc=\Lc_V(U)$ for the class. A \emph{rule of macroscopic values} on $\Lc$ assigns a real number $\ell(A)$ to each observable $A$ in a linear space $\mathcal A$ of real-valued continuous functions on $\Lc$ that contains the constants (here any real-valued continuous function on the class counts as an observable). We require three properties of such a rule.
\begin{enumerate}[label=(\roman*),leftmargin=2.2em]
\item \emph{Linearity}: $\ell(aA+bB)=a\ell(A)+b\ell(B)$ for $A,B\in\mathcal A$ and $a,b\in\R$, since the macroscopic value of the microscopic work of a combined displacement should be the sum of the macroscopic works of its components, $\ell\bigl(\sum_i\delta V_i\Fo_i\bigr)=\sum_i\delta V_i\,\ell(\Fo_i)$.
\item \emph{Positivity}: $\ell(A)\ge0$ whenever $A\ge0$ on $\Lc$, since an observable that is nowhere negative on the class cannot have a negative macroscopic value.
\item \emph{Normalisation}: $\ell(1)=1$, so that constants are read as themselves.
\end{enumerate}

\begin{proposition}[Macroscopic values are probability measures]\label{prop:riesz}
Let $\ell$ be a rule of macroscopic values on a class $\Lc$, defined on a space $\mathcal A$.
\begin{enumerate}[label=(\alph*),leftmargin=2em]
\item If $\mathcal A=C(\Lc)$, there is a unique Radon (regular Borel) probability measure $\mu$ on $\Lc$ with $\ell(A)=\int A\,\dd\mu$ for every $A$.
\item If $\mathcal A$ is any subspace containing the constants (e.g., the span of $1$ and the force observables), then $\ell$ extends to a rule on $C(\Lc)$. So $\ell(A)=\int A\,\dd\mu$ for a probability measure $\mu$ on $\Lc$, whose integrals on $\mathcal A$ are uniquely determined.
\item The same holds on a whole fibre: a linear, positive functional $\ell$ on the space $C_0(\F_V)$ of real-valued continuous functions vanishing at infinity, of norm one in the supremum norm, is $\ell(A)=\int A\,\dd\mu$ for a unique Radon probability measure $\mu$ on $\F_V$. Its extension to a continuous (possibly unbounded) observable $A\ge0$ via monotone limits from $C_0(\F_V)$ equals $\int A\,\dd\mu$.
\end{enumerate}
\end{proposition}

\begin{proof}\leavevmode
\begin{enumerate}[label=(\alph*),leftmargin=2em]
\item This is the Riesz--Markov--Kakutani theorem on the compact space $\Lc$.
\item Since $\sup_\Lc|A|\pm A\ge0$ (the supremum is finite because $\Lc$ is compact), positivity and normalisation give $|\ell(A)|\le\sup_\Lc|A|$, so $\ell$ has norm one, with $\ell(1)=1$. By the Hahn--Banach theorem, $\ell$ extends to a functional $\tilde\ell$ on $C(\Lc)$ with norm one. A norm-one functional with $\tilde\ell(1)=1$ is positive: if $0\le A\le c$ for a constant $c\ge0$, then $|c-\tilde\ell(A)|=|\tilde\ell(c-A)|\le c$, so $\tilde\ell(A)\ge0$. Now apply (a) to $\tilde\ell$.
\item The Riesz--Markov--Kakutani theorem on $\F_V$, and monotone convergence.
\end{enumerate}
\end{proof}

Therefore, a probability measure need not be assumed. It is what any consistent assignment of macroscopic values to observables that vary within a class must amount to. It is supported on the class, so the energy is sharp. Such a measure is in general singular with respect to $\lambda_V$ (every regular shell is $\lambda_V$-null). Part (c) covers states whose energy is not sharp, the preparations of Sec.~\ref{sec:second} being a case in point. We call such a measure an \emph{ensemble}, and write $\rho$ for its density with respect to $\lambda_V$ when it has one, as ensembles from part (c) may. If the force is to have a value under every admissible comparison, $\mathcal A$ must contain the connection-dependent forces $Z_i(h)=\Fo_i+\pb h{G_i}$ for all generators $G_i$ relative to $\Hc^\phys$; part (b) applies to that space too. The proposition says nothing about which measure, and we take this up in the rest of this section.

\subsection{Comparison independence and stationarity}

The connection-dependent part of the averaged work is straightforward. For two Hamiltonian connections with generators $G_i$ and $G'_i$ relative to the same connection, $Z_i(h)-Z'_i(h)=\pb h{G_i-G'_i}$. If an ensemble $\mu$ on $\F_V$ has compact support, as every ensemble on a class does, then for every smooth $G$
\begin{equation}\label{eq:drift}
\int\pb hG\,\dd\mu=-\frac{\dd}{\dd t}\Big|_{t=0}\int G\circ\Psi_t\,\dd\mu ,
\end{equation}
because $\frac{\dd}{\dd t}(G\circ\Psi_t)=\pb Gh\circ\Psi_t$ and compact support allows differentiation under the integral. A change of comparison changes the averaged work by minus the rate at which the mean of its generator drifts at fixed controls. Which measures are acceptable therefore depends on which comparisons are allowed.

Fix a complete Hamiltonian connection $\Hc^0$, with horizontal lifts $Z^0_i$, assuming the model admits one; Section~\ref{sec:models} constructs one for each model treated there, and compact fibres or a global reference frame suffice. The \emph{canonical class} $\Cc_{\rm can}$ is the set of Hamiltonian connections whose horizontal lifts are, in local coordinates on $M$, $Z^0_i+X_{G_i}$, where the generators $G_i$ relative to $\Hc^0$ are the components of a smooth semi-basic one-form $\gamma=\sum_iG_i\,\Pi^*\dd V_i$ on $\E$ such that $\operatorname{supp}\gamma\cap\Pi^{-1}(K)$ is compact for every compact $K\subset M$. The members of this class are all complete. Indeed, along a curve $c(s)$ in $M$, a solution of the transport equation of the connection with lifts $Z^0_i+X_{G_i}$ is given by $y(s)=T^0_s(z(s))$, where $T^0_s$ is transport by $\Hc^0$, a symplectomorphism, and $z(s)$ solves $\dot z=X_{\tilde G_s}(z)$ on the initial fibre with $\tilde G_s=G_s\circ T^0_s$ and $G_s=\sum_i\dot c^{\,i}(s)\,G_i(c(s),\cdot)$. On every compact interval of $s$, $\tilde G_s$ has compact support uniformly in $s$, so this flow is complete.

\begin{theorem}[Comparison independence and stationarity]\label{thm:gauge}
Let $\mu$ be an ensemble on $\F_V$ with compact support (e.g., any ensemble on a class $\Lc_V(U)$). Then the averaged work $\int Z_i(h)\,\dd\mu$ is, for each $i$, the same for all connections in $\Cc_{\rm can}$ if and only if $\mu$ is invariant under the flow $\Psi_t$. An invariant $\mu$ gives the same averaged work for every Hamiltonian connection.
\end{theorem}
\begin{proof}
Suppose $\mu$ is invariant. Its support is compact and invariant. Given any smooth $G$, choose a cutoff $\chi\in C_c^\infty(\F_V)$ equal to $1$ near the support. Then $\pb hG=\pb h{\chi G}$ near the support, and by Eq.~\eqref{eq:drift} $\int\pb hG\,\dd\mu=-\frac{\dd}{\dd t}|_0\int(\chi G)\circ\Psi_t\,\dd\mu=0$. Hence, for two Hamiltonian connections with generators $G_i$ and $G'_i$ relative to the same connection, $\int Z_i(h)\,\dd\mu-\int Z'_i(h)\,\dd\mu=\int\pb h{G_i-G'_i}\,\dd\mu=0$. Conversely, suppose the averaged work is the same throughout $\Cc_{\rm can}$. Given $G_0\in C_c^\infty(\F_V)$, choose a reference frame $\Xi$ over a chart $\mathcal N\ni V$ and a cutoff $\varphi\in C_c^\infty(\mathcal N)$ with $\varphi(V)=1$. Define $G(\Xi(V',y))=\varphi(V')\,G_0(\Xi_V(y))$ on $\Pi^{-1}(\mathcal N)$ and $G=0$ elsewhere, so that $G=G_0$ on $\F_V$. Then the connection obtained from $\Hc^0$ by adding $\gamma=G\,\Pi^*\dd V_1$, with lifts $Z^0_i+\delta_{i1}X_G$ on $\Pi^{-1}(\mathcal N)$ and $Z^0_i$ elsewhere, lies in $\Cc_{\rm can}$, and comparing it with $\Hc^0$ gives $\int\pb h{G_0}\,\dd\mu=0$. Applying this to $G_0\circ\Psi_t\in C_c^\infty$ (which is legitimate since the flow is complete, Lemma~\ref{lem:basic}), together with $\Psi_{t+s}=\Psi_t\circ\Psi_s$ and Eq.~\eqref{eq:drift} at $s=0$, shows that $\int G_0\circ\Psi_t\,\dd\mu$ has zero derivative for every $t$. A Radon measure is determined by its integrals against $C_c^\infty$, so $(\Psi_t)_\#\mu=\mu$.
\end{proof}

Theorem~\ref{thm:gauge} locates the physical input. We take as a postulate that the macroscopic values of the forces are independent of the choice of comparison within the canonical class. The Hamiltonians determine the dynamics, but nothing identifies points in neighbouring phase spaces other than the preservation of the symplectic structure. By Eq.~\eqref{eq:drift}, the postulate says that there are no mean drifts at fixed controls, and that is precisely how it would be tested. The ensemble is derived, but not from nothing: stationarity is reinterpreted as a symmetry of the averaged work. Smaller classes of comparison lead to weaker conditions. For confined particles, comparisons generated by wall motions give rise to only generalised virial identities, and some non-stationary measures pass every such test (Sec.~\ref{sec:chambers}).

\subsection{The microcanonical measure}

At a regular value $U$ of $h_V$, define $\nu_{V,U}$ to be the \emph{Liouville shell measure} on $\Lc_V(U)$, the measure induced by $\lambda_V$ (the Liouville measure divided by $\dd h_V$), and let $g(V,U)=\nu_{V,U}(\Lc_V(U))$ be its total mass, the \emph{density of states}.

\begin{corollary}[The microcanonical measure]\label{cor:mc}
Let $(V,U)\in P$ with $U$ a regular value of $h_V$, and let $\mu$ be an ensemble on the class $\Lc_V(U)$ whose averaged work is independent of the comparison within $\Cc_{\rm can}$, so that $\mu$ is invariant by Theorem~\ref{thm:gauge}. Suppose that $\mu$ is absolutely continuous with respect to $\nu_{V,U}$ and that $\Psi_t$ is ergodic on $\Lc_V(U)$ for $\nu_{V,U}$. Then $\mu$ is the \emph{microcanonical measure} $\mu^\mc_{V,U}=\dfrac{\nu_{V,U}}{g(V,U)}$.
\end{corollary}
\begin{proof}
$\nu_{V, U}$ is flow-invariant by Liouville's theorem, conservation of $h_V$, and the coarea formula. Write $\mu=\varrho\,\nu_{V,U}$ with Radon--Nikodym density $\varrho$. Invariance of $\mu$ and $\nu_{V,U}$ and uniqueness of Radon--Nikodym derivatives give $\varrho\circ\Psi_t=\varrho$ almost everywhere for each $t$. By ergodicity, $\varrho$ is almost everywhere constant, and normalisation determines the constant.
\end{proof}

Support on the class that sharply fixes the energy is automatic here: the measure lives on the macroscopic state it describes. Absolute continuity excludes invariant measures on $\nu_{V,U}$-null sets (for $n\ge2$, e.g., a periodic orbit), which ergodicity relative to $\nu_{V, U}$ allows. Ergodicity is a genuine assumption: generic Hamiltonian systems on compact symplectic manifolds are neither integrable nor ergodic~\cite{MarkusMeyer1974}. Shell measures are required at every energy level, including at the critical values. We make this regularity assumption and check it for confined particles and for the paramagnet, including their critical energies, in Sec.~\ref{sec:models}.

\begin{definition}[Regularity]\label{def:G4}
A model is \emph{regular} if, on the open set $P=\{(V,U):U_{\min}(V)<U<U_{\max}(V)\}$, the following hold.
\begin{enumerate}[label=(G4\alph*),leftmargin=3em]
\item $\Gamma$ is of class $C^1$, $g:=\partial_U\Gamma>0$, and $\Gamma(V,U)$ tends to $0$ as $U\downarrow U_{\min}(V)$ and to $\lambda(\F)$ as $U\uparrow U_{\max}(V)$.
\item For each $(V,U)\in P$ there is a flow-invariant probability measure $\mu^\mc_{V,U}$ on $\Lc_V(U)$, equal to $\nu_{V,U}/g$ at regular values, such that, for every continuous function $A$ on $\E$, the function $u\mapsto\int_{\{h_V\le u\}}A\,\dd\lambda_V$ is differentiable at $u=U$, with derivative $g(V,U)\avg A_{V,U}$, where $\avg A_{V,U}=\int A\,\dd\mu^\mc_{V,U}$ is the \emph{microcanonical average}; moreover, $(V,U)\mapsto g(V,U)\avg A_{V,U}$ is continuous.
\end{enumerate}
\end{definition}

On the open set of $(V, U)$ with $U$ a regular value of $h_V$, regularity holds by Ehresmann's fibration theorem and the coarea formula. It is a condition only at critical energies, including the boundary values $U_{\min}$ and $U_{\max}$, where (G4a) also requires the limits. At an interior critical energy, Corollary~\ref{cor:mc} does not hold: a shell measure $\nu_{V, U}$ does not exist, and an invariant ensemble for the class need not be $\mu^\mc_{V, U}$ (for example, a point mass at a critical point of $h_V$, which the flow fixes, is invariant). Still, the measure in (G4b) is fixed by continuity. Sard's theorem tells us that the set of critical values of the proper function $h_V$ is closed and has measure zero, so regular values are dense, and because $g>0$ is continuous, the continuity in (G4b) makes $\mu^\mc_{V,U}$ the weak limit of $\mu^\mc_{V,U'}$ as $U'\to U$ through regular values. Therefore, it is the unique extension of the ensembles identified by Corollary~\ref{cor:mc} that remains weakly continuous with respect to $U$.

\section{Roberts's bundle as the energy quotient}\label{sec:roberts}

The energy map $\varepsilon=(\Pi,h)$ is a bundle morphism from $\E$ to $M\times\R$ over $M$. On $\varepsilon^{-1}(P)$, it is a proper surjection onto $P$, hence the quotient map of Sec.~\ref{sec:classes}, with the classes as fibres. It is not a submersion at the critical points of $h_V$, and it identifies distinct invariant components of a shell; this is where ergodicity comes into the geometry. The vector fields $Z_i$ do not descend, since $\varepsilon_*Z_i=\partial_{V_i}+Z_i(h)\,\partial_U$ varies around a shell, but their shell averages do lie in $T_{(V, U)}P$.

\begin{lemma}[Helmholtz identity]\label{lem:helmholtz}
For a regular model, every $(V,U)\in P$ and every Hamiltonian connection,
\begin{equation}\label{eq:helmholtz}
\partial_{V_i}\Gamma=-g\,\avg{Z_i(h)}_{V,U}=-g\,\avg{\Fo_i}_{V,U}.
\end{equation}
\end{lemma}
\begin{proof}
First let $\Hc=\Hc^\Xi$ be the frame connection of a reference frame $\Xi$ over $\mathcal N\ni V$, and write $h^\Xi(V',y)=h(\Xi(V',y))$ for the Hamiltonian in the frame, so that $(Z^\Xi_ih)\circ\Xi=\partial_{V_i}h^\Xi$. Take smooth non-increasing functions $f_n$ with $f_n=1$ on $(-\infty,U]$ and $f_n=0$ on $[U+1/n,\infty)$, for $n$ large enough that $[U,U+1/n]\subset(U_{\min}(V'),U_{\max}(V'))$ for $V'$ near $V$. By \ref{G2}, $f_n(h^\Xi(V',\cdot))$ has support in a fixed compact set for $V'$ near $V$. So $\Gamma_n(V')=\int f_n(h^\Xi(V',y))\,\dd\lambda(y)$, with $\lambda$ the Liouville measure of $\F$, is differentiable, with
\begin{equation*}
\partial_{V_i}\Gamma_n=\int f_n'(h^\Xi)\,\partial_{V_i}h^\Xi\,\dd\lambda=\int f_n'(u)\,g(V',u)\avg{Z^\Xi_ih}_{V',u}\,\dd u ,
\end{equation*}
where the second equality is (G4b) applied to the continuous function $A=Z^\Xi_ih$ (multiplied by a cutoff in $V'$ equal to $1$ near $V$), since $u\mapsto\int_{\{h_{V'}\le u\}}A\,\dd\lambda_{V'}$ is the distribution function of the push-forward of $A\,\lambda_{V'}$ under $h_{V'}$. As $n\to\infty$, $\Gamma_n\to\Gamma(\cdot,U)$ pointwise, and $\partial_{V_i}\Gamma_n\to-g(\cdot,U)\avg{Z^\Xi_ih}_{\cdot,U}$ locally uniformly by the continuity in (G4b). Hence $\partial_{V_i}\Gamma=-g\avg{Z^\Xi_ih}$.

For a general Hamiltonian connection, $Z_i(h)-Z^\Xi_i(h)=\pb h{G_i}$. Writing $G$ for $G_i$, multiplied by a cutoff in $V'$ equal to $1$ near $V$ (which changes nothing on $\F_V$), it suffices that $I(u)=\int_{\{h_V\le u\}}\pb hG\,\dd\lambda_V$ vanishes for every $u\in(U_{\min}(V),U_{\max}(V))$, for then (G4b) gives $g\avg{\pb hG}=0$. Now $f_n(h)\pb hG=-X_h(f_n(h)G)$, with $f_n$ as above but with $u$ in place of $U$, since $X_hf_n(h)=0$. The function $f_n(h)G$ has compact support by~\ref{G2}, and $X_h$ is divergence free, so $\int f_n(h)\pb hG\,\dd\lambda_V=0$. Dominated convergence gives $I(u)=0$. The physical connection is Hamiltonian, which gives the second equality.
\end{proof}

For a fixed phase space, the identity is classical~\cite{Campisi2005,Campisi2015}, and the proof above extends it to critical energies and to every Hamiltonian connection. The second equality says that the drag bracket in Eq.~\eqref{eq:Phat} has zero microcanonical average. For affine comparison maps of chambers, this is the virial theorem. At fixed $\Gamma$, this result establishes that $(\partial U/\partial V_i)_\Gamma=\avg{\Fo_i}$, Jarzynski's one-degree-of-freedom statement~\cite{Jarzynski2013} in a general setting.

\begin{definition}[Macroscopic work and heat]\label{def:macro}
On $P$ let
\begin{equation}
P_i(V,U)=-\avg{\Fo_i}_{V,U},\qquad \omega=-\sum_iP_i\,\dd V_i,\qquad \xi=\dd U-\omega .
\end{equation}
\end{definition}

$P_i$ is the \emph{mean generalised pressure} conjugate to $V_i$, the macroscopic value of $-\Fo_i$ on the class, that is, of the generalised force the system exerts on the controls; $\omega$ and $\xi$ are the \emph{macroscopic work and heat forms}. For a piston, $P_i$ is the pressure. For a paramagnet, it is the magnetisation. This allows $-\sum_i P_i\,\dd V_i$ to represent the work done on the system in a quasistatic step. This is the operational definition of Roberts's generalised pressures.

\begin{theorem}[Roberts's bundle]\label{thm:roberts}

Let the model be regular. All objects in the following are independent of the choice of connection and the choice of trivialisation.

\begin{enumerate}[label=(\roman*),leftmargin=2.2em]

\item $\pi:P\to M$ is a $C^1$ fibre bundle whose fibre is an open interval. It is globally trivialised by $(V,U)\mapsto(V,\Gamma(V,U))$, which maps $P$ onto $M\times(0,\lambda(\F))$.

\item $\omega$ is a semi-basic form with continuous coefficients, $\xi(\partial_U)=1$, so that $\ker\xi\cap\ker\pi_*=\{0\}$, and $\dd U=\omega+\xi$ on all of $P$.

\item $g\,\xi=\dd\Gamma$. Let $f$ be any $C^1$ function on $(0,\lambda(\F))$ such that $f'>0$. Then $\xi=T_f\,\dd S_f$ where $S_f=f(\Gamma)$ and $T_f=[g\,f'(\Gamma)]^{-1}>0$.

\item $H=\ker\xi$, the \emph{adiabatic connection}, is a flat Ehresmann connection: it is integrable, and its leaves are the level sets of $\Gamma$, the \emph{adiabatic hypersurfaces}.

\item If $f$ in (iii) maps $(0,\lambda(\F))$ onto $\R$, then $(\R,+)$ acts on $P$ by $S_f\mapsto S_f+r$ for $r\in\R$. This action preserves $H$. $\alpha=\xi/T_f=\dd S_f$ defines a principal connection of zero curvature, where $T_f=(\partial U/\partial S_f)_V$. For $f=k_B\ln(\,\cdot\,/\Gamma_\refv)$, with $k_B$ Boltzmann's constant and $\Gamma_\refv>0$ a reference volume, this requires $\lambda(\F)=\infty$.

\item Jauch's conservation law holds globally: every adiabat, that is, every piecewise $C^1$ curve $c$ in $P$ with $\xi(\dot c)=0$, whose projection to $M$ is a closed loop, is itself closed, and the work along it vanishes.

\item For every Hamiltonian connection, the horizontal lifts $X_i=\partial_{V_i}-P_i\partial_U$ are the microcanonical averages of $\varepsilon_*Z_i$.

\end{enumerate}

\end{theorem}
\begin{proof}

By Lemma~\ref{lem:helmholtz}, $P_i=g^{-1}\partial_{V_i}\Gamma$, which is continuous and independent of all choices.

\begin{enumerate}[label=(\roman*),leftmargin=2.2em]

\item $P$ is open, since $U_{\min}$ is continuous and $U_{\max}$ is lower semicontinuous. For fixed $V$, $U\mapsto\Gamma(V,U)$ is strictly increasing with limits $0$ and $\lambda(\F)$, by (G4a). So $(V,U)\mapsto(V,\Gamma)$ is a $C^1$ bijection onto $M\times(0,\lambda(\F))$ with $\partial_U\Gamma>0$, hence a $C^1$ diffeomorphism commuting with the projections.

\item $\omega$ has no $\dd U$ term, $\xi(\partial_U)=1$, and $\dd U=\omega+\xi$ by definition. Since $\omega=\dd U-g^{-1}\dd\Gamma$ by (iii), $\omega$ does not depend on the choice of coordinates on $M$.

\item $\dd\Gamma=g\,\dd U+\sum_i\partial_{V_i}\Gamma\,\dd V_i=g(\dd U+\sum_iP_i\,\dd V_i)=g\,\xi$. Then for $f$ in the assertion we find $\dd S_f=f'(\Gamma)\,g\,\xi$.

\item Since $\xi(\partial_U)=1$, $H$ is complementary to the vertical direction, so it is an Ehresmann connection. By (iii), $H=\ker\dd\Gamma$ is tangent to the level sets of $\Gamma$, which are $C^1$ hypersurfaces because $\partial_U\Gamma>0$; hence $H$ is integrable and flat. Where $\Gamma$ is $C^2$, this can be checked directly: $X_i(\Gamma)=\partial_{V_i}\Gamma-P_ig=0$, so $[X_i,X_j](\Gamma)=0$; the bracket is vertical and $\partial_U\Gamma\neq0$, so $[X_i,X_j]=0$.

\item In the trivialisation $(V,S_f)$ the action is $(V,S_f)\mapsto(V,S_f+r)$, free and transitive on fibres, and it preserves $\dd S_f$, hence $\ker\xi$. The fundamental field $\partial_{S_f}$ has $\alpha(\partial_{S_f})=1$, and $\alpha$ is invariant, so $\alpha$ is a principal connection for $\R$. It is exact, $\alpha=\dd S_f$, so its curvature vanishes ($\dd\alpha=0$ in the classical sense where $\Gamma$ and $f$ are $C^2$). Finally $\dd U=T_f\,\dd S_f+\omega$ gives $(\partial U/\partial S_f)_V=T_f$. The logarithm maps $(0,\lambda(\F))$ onto $\R$ exactly when $\lambda(\F)=\infty$.

\item Along an adiabat $c$, $\frac{\dd}{\dd t}\Gamma(c(t))=g(c(t))\,\xi(\dot c(t))=0$ wherever $c$ is differentiable, so $\Gamma$ is constant along $c$. If the projection is closed, both ends lie over the same $V$, where $U\mapsto\Gamma(V, U)$ is injective, so the ends coincide. Then $\int_c\omega=\int_c\dd U-\int_c\xi=0$.

\item Averaging the $\partial_U$-coefficient $Z_i(h)$ of $\varepsilon_*Z_i=\partial_{V_i}+Z_i(h)\partial_U$ over $\mu^\mc_{V,U}$ gives $-P_i$ by Lemma~\ref{lem:helmholtz}, so the average is $\partial_{V_i}-P_i\partial_U$, and $\xi(X_i)=0$.
\end{enumerate}
\end{proof}

Items (i)--(ii) are Roberts's four postulates, now derived; (iii)--(v) give his equilibrium case globally; (vi) is the hypothesis of his treatment of Jauch~\cite{Jauch1972, RobertsFoP}, now a consequence; (vii) states how the macroscopic connection arises as the microcanonical average of the microscopic one. The flatness in (iv) is not inherited from $\E$, since, for $m\ge2$, a Hamiltonian connection with $X_{K_{ij}}\neq0$ gives the same $\omega$. Nor does it follow from stationarity, since invariant assignments can be curved (Example~\ref{ex:osc}). It comes from the Helmholtz identity, which makes every $P_i$ a ratio of derivatives of the single function $\Gamma$, $gP_i=\partial_{V_i}\Gamma$, so that $g\,\xi=\dd\Gamma$. Roberts uses smooth manifolds and forms~\cite{RobertsHeatGauge}. Assuming (G4a), the trivialisation in (i) is only $C^1$, and $\omega$ and $\xi$ are only continuous, so flatness in (iv) means integrability, with leaves of the foliation being level sets of $\Gamma$. To establish adiabatic transport with trivial holonomy (Corollary~\ref{cor:topology}), no further assumptions are necessary. For classical curvature calculations, it is required that $\Gamma\in C^2$. When $\Gamma$ and $f$ are smooth (for example, near points $(V, U)$ where $U$ is a regular value of $h_V$), Roberts’s setup can be used.

Item (iii) shows the limits of the \emph{mechanical reduction}. Any $C^1$ function $f$ with $f'>0$ gives an equally good integrating factor~\cite{Campisi2015}, $1/T_f$. The scale needs a calibration. For models with quadratic kinetic energy, setting the temperature $T_f$ equal to the kinetic temperature gives the choice $S=k_B\ln(\Gamma/\Gamma_\refv)$, where $\Gamma_\refv>0$ is a reference volume (Lemma~\ref{lem:kinetic}). For models with fibres of finite volume, as in spin systems, $k_B\ln\Gamma$ has an upper bound and $S\mapsto S+r$ only defines a local action (Sec.~\ref{sec:magnet}). A global action needs a different $f$, such as $k_B\ln[\Gamma/(\lambda(\F)-\Gamma)]$, and with it a different temperature scale. Roberts considers the vertical translations as changes in hidden energy~\cite{RobertsHeatGauge}. Translations of $U$ do not preserve $H$ in general (Example~\ref{ex:gas}).

\section{Curvature, ergodicity and one-dimensional fibres}\label{sec:curv}

Ergodicity was introduced, together with absolute continuity, solely to guarantee the uniqueness of the measure. On a shell where the flow is not ergodic, the class carries many invariant ensembles, and they need not determine the same work form. Those of bounded energy have compact support (Lemma~\ref{lem:basic}) and are comparison-independent by Theorem~\ref{thm:gauge}. For those of unbounded energy, the same holds for every generator $G$ with $\pb hG$ integrable, by disintegrating the ensemble over the compact energy shells.

\begin{proposition}[Curvature of a state assignment]\label{prop:curv}
Let a \emph{state assignment} be a family of invariant ensembles $\mu_{V,U}$, one for each $(V,U)$ in an open set $W\subset P$, on the fibres $\F_V$ with mean energy $\int h\,\dd\mu_{V,U}=U$ (for example, ensembles on the classes $\Lc_V(U)$), whose force means $P^\mu_i=-\int\Fo_i\,\dd\mu_{V,U}$ are finite and of class $C^1$ on $W$. Let the heat form be $\xi^\mu=\dd U+\sum_iP^\mu_i\,\dd V_i$, the connection be $H^\mu = \ker\xi^\mu$, and $X_i = \partial_{V_i} - P^\mu_i \partial_U$ be the horizontal lifts; since the $\Fo_i$ are the components of the semi-basic one-form $\dd h\circ\hor^\phys$, $\xi^\mu$ does not depend on the coordinates on $M$. Then on $W$
\begin{equation}\label{eq:curvcoord}
\Omega^{H^\mu}(X_i,X_j)=\bigl(X_i(P^\mu_j)-X_j(P^\mu_i)\bigr)\,\partial_U ,
\end{equation}
and for $m=2$, $\xi^\mu\wedge\dd\xi^\mu=(X_1P^\mu_2-X_2P^\mu_1)\,\dd U\wedge\dd V_1\wedge\dd V_2$. If the model is regular, $\mu=\mu^\mc$ on $W$, and $\Gamma$ is of class $C^2$ there, the curvature vanishes on $W$.
\end{proposition}
\begin{proof}
The horizontal lift of $\partial_{V_i}$ is $X_i$. Its bracket is $[X_i,X_j]=-(X_iP^\mu_j-X_jP^\mu_i)\partial_U$, which is vertical. Therefore, $\Omega^{H^\mu}(X_i,X_j)=-\ver[X_i,X_j]$, with $\ver$ the vertical projection of $H^\mu$, is given by Eq.~\eqref{eq:curvcoord}. Evaluating $\xi^\mu\wedge\dd\xi^\mu$ on $(\partial_U,\partial_{V_1},\partial_{V_2})$ we get the second formula. The microcanonical case is Theorem~\ref{thm:roberts}(iv).
\end{proof}

Here $X_iP^\mu_j$ is the response of the pressure $P^\mu_j$ to an adiabatic displacement of $V_i$, and curvature is the antisymmetric part of this adiabatic response. Flatness is adiabatic reciprocity, corresponding to the Maxwell relation $(\partial P_j/\partial V_i)_S=(\partial P_i/\partial V_j)_S$ in local coordinates $(V,S)$ where an entropy $S$ exists. With one control parameter, the curvature vanishes. To apply Roberts's principal-bundle construction, $H^\mu$ must moreover be invariant under an $\R$-action, which need not be the case if $H^\mu$ is curved.

\begin{example}[Two oscillators]\label{ex:osc}
Let $\F=\R^4$ with coordinates $(x,y,p_x,p_y)$, $h=\tfrac12(p_x^2+p_y^2+k_1x^2+k_2y^2)$ with work configurations the stiffnesses $(k_1,k_2)\in(0,\infty)^2$, the product connection, and $\Fo_i=\partial_{k_i}h$. The mode energies $E_1=\tfrac12(p_x^2+k_1x^2)$ and $E_2=\tfrac12(p_y^2+k_2y^2)$ are constants of motion. Thus the flow on the energy shell is not ergodic. Under the microcanonical assignment, we have $\Gamma=2\pi^2U^2/\sqrt{k_1k_2}$ and $P_i=-U/(4k_i)$, with vanishing curvature. For any invariant probability measure with finite mean energy, the virial identity for each mode gives $\avg{x^2/2}=\avg{E_1}/(2k_1)$ and $\avg{y^2/2}=\avg{E_2}/(2k_2)$. An assignment with $\avg{E_1}=aU$ and $\avg{E_2}=(1-a)U$, for an \emph{energy split} $a(k_1,k_2)\in[0,1]$ of class $C^1$, therefore has $P_1=-aU/(2k_1)$, $P_2=-(1-a)U/(2k_2)$ and
\begin{equation}
X_1(P_2)-X_2(P_1)=\frac{U\,(k_1\partial_{k_1}a+k_2\partial_{k_2}a)}{2k_1k_2}.
\end{equation}
This vanishes if and only if $a$ is homogeneous of degree zero, which includes every constant: the assignment with $a=0.3$ is flat but not microcanonical. For $a=k_1/(k_1+k_*)$ with fixed $k_*>0$ it equals $Uk_*/[2k_2(k_1+k_*)^2]\neq0$.
\end{example}

\begin{proof}[Verification]
The sublevel set $\{h\le U\}$ is a solid ellipsoid in $\R^4$ of volume $\tfrac{\pi^2}2(2U)^2/\sqrt{k_1k_2}$. Every $U>0$ is a regular value of $h$, so the model is regular, $\Gamma$ is smooth on $P$, and Lemma~\ref{lem:helmholtz} gives $P_i=g^{-1}\partial_{k_i}\Gamma$. For an invariant probability measure $\mu$ of finite mean energy, the function $xp_x$ is $\mu$-integrable, because $|xp_x|\le h/\sqrt{k_1}$, and so is its time derivative $\pb{xp_x}h=p_x^2-k_1x^2$, because $|p_x^2-k_1x^2|\le2h$. Therefore, $\int(xp_x)\circ\Psi_t\,\dd\mu$ is constant and, by dominated convergence, its derivative $\avg{p_x^2-k_1x^2}$ vanishes; similarly for $y$. Substituting the resulting $P_1$ and $P_2$ into Eq.~\eqref{eq:curvcoord} gives the curvature, and since $U>0$, Euler's theorem gives the equivalence with homogeneity of degree zero.
\end{proof}

There are three key lessons here. First, flatness does not guarantee a microcanonical assignment. Second, curvature characterises how the assignment changes over a neighbourhood, not the state at a point. Under the microcanonical measure $\mu^\mc$, the ratio $s = E_1/U$ is uniformly distributed over $[0,1]$. For values of $a$ satisfying $|a - \tfrac12| \le \tfrac16$, the probability measure $[1+6(a-\tfrac12)(2s-1)]\,\dd\mu^\mc$ on the class is also invariant, with average value of $E_1$ given by $aU$. With $a=k_1/(k_1+k_*)$, which satisfies this bound for $\tfrac12k_*\le k_1\le2k_*$, the measure equals $\mu^\mc$ exactly at $k_1=k_*$, yet the curvature coefficient $X_1(P^\mu_2)-X_2(P^\mu_1)$ there is $U/(8k_2k_*)$, by the formula of Example~\ref{ex:osc}. Thus, non-vanishing curvature implies only that the assignment is not microcanonical throughout any neighbourhood. In this way, curvature indicates departure from equilibrium, as proposed by Roberts~\cite{RobertsHeatGauge}. Third, slow isolated driving does not produce the curved assignment: the actions $E_i/\sqrt{k_i}$ are adiabatic invariants~\cite{Kulsrud1957}, and a fixed action ratio gives a flat, degree-zero $a$. This example merely shows that assignments exist with non-vanishing curvature. It does not provide a mechanism for generating them.

The example also clarifies the limitations of one-dimensional fibres. Consider a collection of admissible preparations. The mean work depends only on the class $(V,U)$ if and only if all admissible preparations with the same $(V,U)$ give the same mean forces. In general, predicting the system's future behaviour may require additional information. The presence of other conserved quantities does not by itself settle the question. Consider two uncoupled ideal gases, in three-dimensional chambers, with energies $E_1, E_2$ and volumes $V_1, V_2$ which may be independently varied. For stationary states in the hard-wall limit (Example~\ref{ex:gas}), $P_i=2E_i/(3V_i)$. Thus, for a fixed total energy $E_1+E_2$, changing the partition of the energy between the two gases changes the pressures on the pistons. Thus, a two-dimensional fibre is required to capture the forces.

On the other hand, for two uncoupled harmonic oscillators with a common stiffness $k$, the virial theorem implies $P_k=-U/(2k)$ for any invariant measure of mean energy $U$, even though $E_1$ and $E_2$ are separately conserved. Thus, only one energy parameter is required to capture this force. In general, when the admissible preparations satisfy this criterion, Roberts's model of hidden energy lumped into one parameter is correct. When they do not, Roberts's single-form construction does not merely need a larger fibre; it stops applying.

\begin{corollary}[What curvature can and cannot detect]\label{cor:limits}
Consider assignments as in Proposition~\ref{prop:curv}.
\begin{enumerate}[label=(\alph*),leftmargin=2em]
\item If $m=1$, $H^\mu$ is flat for every assignment.
\item For $m\ge2$, there are assignments for which $H^\mu$ is flat on an open set where $\mu$ is nowhere microcanonical, and assignments for which it is curved at a point where $\mu$ is microcanonical.
\item Suppose a space of macroscopic states, with projection $\pi$ to $M$, has fibres of dimension $r>1$. Then there exists no one-form $\xi$ on that space such that $\ker\xi \cap \ker \pi_*=\{0\}$. Hence no Ehresmann connection is defined by a single heat form.
\end{enumerate}
\end{corollary}
\begin{proof}
(a) For $m=1$ there are no pairs $i\neq j$ in Eq.~\eqref{eq:curvcoord}. (b) Example~\ref{ex:osc}; for $m>2$, add $m-2$ work coordinates on which $h$ does not depend, so that the corresponding force means and curvature components vanish. (c) The restriction of $\xi$ to the vertical space of dimension $r$ is of rank at most one, and so its kernel has dimension at least $r-1\ge 1$.
\end{proof}

\section{Topology: no geometric entropy from microcanonical forces}\label{sec:topology}

\begin{corollary}\label{cor:topology}
For a regular model, every loop in $M$, whether contractible or not, has a unique adiabatic lift through each point of $P$ over its base point, and this lift is closed. For every entropy scale $S_f$ of Theorem~\ref{thm:roberts}(v), Roberts's geometric entropy of every loop is zero. This result does not depend on the existence of a global trivialisation of $\E\to M$.
\end{corollary}
\begin{proof}
Regardless of the monodromy of $\E$, the phase volume $\Gamma(V,U)$, the Liouville volume of the sublevel set $\{h_V\le U\}$, is a single-valued function on $P$, whose level sets are the adiabatic hypersurfaces. By Theorem~\ref{thm:roberts}(i), $(V,U)\mapsto(V,\Gamma)$ is a global trivialisation of $P$, and the adiabatic lift of a loop through a given point is obtained by holding $\Gamma$ fixed; so it exists and is unique. The argument in Theorem~\ref{thm:roberts}(vi) concerning the endpoints then shows that the lift is closed, with no requirement of the loop being contractible. Roberts's geometric entropy of a loop $\Lambda$ in $M$ is given by $E_\Lambda=\int_\Lambda B$, where $B=\sigma^*(\dd S_f-\alpha)$ for a section $\sigma$ of $P$, which exists because $P$ is globally trivial. By Theorem~\ref{thm:roberts}(v), $\alpha=\dd S_f$, so $B=0$ and $E_\Lambda=0$.
\end{proof}

This is consistent with Jarzynski's anholonomy of classical parallel transport~\cite{Jarzynski1995}. While parallel transport of individual microstates can have holonomy, this holonomy does not descend to the adiabatic transport on $P$ defined by the microcanonical mean forces.
Roberts's rotor~\cite{RobertsHeatGauge} has $M=S^1$ parametrised by the angle $\phi$, $\alpha=\dd S-\kappa\,\dd\phi$ where $\kappa$ is a constant twist, and $U=CT$ with heat capacity $C$ and temperature $T=T_0e^{S/C}$, for a constant $T_0$. The work form contains an applied torque. One full adiabatic turn increases the principal coordinate $S$ by $2\pi\kappa$. Corollary~\ref{cor:topology} implies that these forms cannot arise from the microcanonical mean forces of any regular model. The corollary excludes one source of geometric entropy but does not identify the mechanism in Roberts's example. Possible sources include non-microcanonical assignments, which permit holonomy around a non-contractible loop even with one control, as well as finite-rate processes.

\section{Processes and the second law}\label{sec:second}

\subsection{Energy balance}

Theorem~\ref{thm:roberts} is static: it concerns forms on $P$. To apply it to processes, let $V(t)$, $t\in[0,\tau]$, be a $C^1$ protocol of duration $\tau$. We may also have a possibly time-dependent vertical vector field $Y^\nc$ representing additional forces (friction, stirring). Microstates now evolve under the evolution maps $\Psi_{0,t}:\F_{V(0)}\to\F_{V(t)}$ generated by the time-dependent vector field $Y=\sum_i\dot V_iZ^\phys_i+X_{h_{V(t)}}+Y^\nc$ along the fibres over $V(t)$. Consider an initial ensemble on $\F_{V(0)}$, a probability measure by Proposition~\ref{prop:riesz}(c), which we denote by $\rho_0$ and identify with its density when it has one. Let $\rho_t=(\Psi_{0,t})_\#\rho_0$ denote the ensemble at time $t$ with mean $\avg{\cdot}_{\rho_t}$, and $P_\nc=Y^\nc(h)$ denote the power of the additional forces. Lastly, let $c(t)=(V(t),U(t))$ be the projected curve in $P$, where $U(t)=\avg{h_{V(t)}}_{\rho_t}$.

\begin{proposition}[Energy balance]\label{prop:process}
Let the model be regular. Assume that the evolution maps exist on $[0,\tau]$ for $\rho_0$-almost every initial point, that $h$, $\Fo_i$ and $P_\nc$ are $\rho_t$-integrable, that $\bigl|\bigl(\sum_i\dot V_i\Fo_i+P_\nc\bigr)\circ\Psi_{0,t}\bigr|$ is bounded on $[0,\tau]$ by a $\rho_0$-integrable function independent of $t$, and that $c(t)\in P$. Then
\begin{align}
\dot U&=\sum_i\dot V_i\,\avg{\Fo_i}_{\rho_t}+\avg{P_\nc}_{\rho_t},\label{eq:Udot}\\
\xi(\dot c)&=\sum_i\dot V_i\bigl[\avg{\Fo_i}_{\rho_t}+P_i(c)\bigr]+\avg{P_\nc}_{\rho_t}.\label{eq:xidot}
\end{align}
If the mean forces track their microcanonical values, $\avg{\Fo_i}_{\rho_t}=-P_i(c(t))$, then $\xi(\dot c)=\avg{P_\nc}_{\rho_t}$. If in addition $P_\nc=0$, then $c$ is an adiabat and $\Gamma(c(t))$ is constant.
\end{proposition}
\begin{proof}
By definition of the push-forward, $\avg{h_{V(t)}}_{\rho_t}=\int h(\Psi_{0,t}(y))\,\dd\rho_0(y)$. The derivative of $t\mapsto h(\Psi_{0,t}(y))$ is $\dd h(Y)=\sum_i\dot V_i\Fo_i+P_\nc$, evaluated at $\Psi_{0,t}(y)$, since $h$ does not depend explicitly on $t$, $\dd h(Z^\phys_i)=\Fo_i$ and $\dd h(X_h)=0$. The domination hypothesis allows differentiation under the integral, which gives Eq.~\eqref{eq:Udot}. Since this identity is purely the result of transport, it holds whether or not $Y^\nc$ preserves $\lambda$. Using $\xi=\dd U+\sum_iP_i\,\dd V_i$ we then obtain Eq.~\eqref{eq:xidot}. Under tracking, the brackets are zero, and with $P_\nc=0$, we have $\dd\Gamma(\dot c)=g\,\xi(\dot c)=0$, so $\Gamma(c(t))$ is constant.
\end{proof}

The sum $\sum_i\dot V_i\bigl[\avg{\Fo_i}_{\rho_t}+P_i(c)\bigr]$ in Eq.~\eqref{eq:xidot} is a \emph{mismatch power}. Each bracket is zero if and only if the mean force $\avg{\Fo_i}_{\rho_t}$ equals its microcanonical value $\avg{\Fo_i}_{c(t)}=-P_i(c(t))$ on the shell corresponding to the projected state. Thus, $\xi(\dot c)$ is the power of the additional forces only when the mismatch power vanishes, in particular under tracking, and even then, calling that power ``heat'' is a physical identification: stirring is work. In an insulated finite-rate drive, the additional power is zero, yet $\xi(\dot c)$ can be non-zero. For a harmonic oscillator, $h=\tfrac12(p^2+kq^2)$ with control $k$, $\dot k\neq0$ on $(0,\tau)$, and $\Fo=q^2/2$, tracking at all times means $\avg{p^2}_{\rho_t}=k(t)\avg{q^2}_{\rho_t}$; the equations of motion then give $\frac{\dd}{\dd t}\avg{qp}=\avg{p^2}-k\avg{q^2}=0$, so from a microcanonical start $\avg{qp}=0$ throughout and $\avg{q^2}$, $\avg{p^2}$ are constant, which is incompatible with $\avg{p^2}=k(t)\avg{q^2}$ unless $k$ is constant. Hence $\xi(\dot c)\neq0$ at some time at which $k$ varies. The mismatch power detects departures from equilibrium even with a single control, whereas curvature cannot. Its sign is not fixed, so even after division by $T$ it is not an entropy production rate. Under ergodic adiabatic-averaging conditions~\cite{Hertz1910,Rugh2001,Ott1979}, slow driving approximately conserves $\Gamma$; tracking of every force needs further dynamical control and is not established here.

\subsection{The second law is an assumption}

Since $\xi/T_f=\dd S_f$ on $P$ (Theorem~\ref{thm:roberts}(iii)), $\oint\xi/T_f=0$ around every piecewise $C^1$ closed curve in $P$. Thus, the microcanonical connection satisfies Roberts's geometric Clausius inequality with equality~\cite{RobertsHeatGauge}. Along a process with $c(t)\in P$, $\int_c\xi/T_f=S_f(c(\tau))-S_f(c(0))$, with the integrand being the mismatch power over $T_f$ for an insulated drive. Nothing in the geometry of $P$, nor in Hamiltonian dynamics, fixes the sign of this integral. Thus, the second law enters through an additional assumption about the system's initial preparations.

\begin{assumption}[Passive preparation]\label{ass:P}
Processes of a thermally isolated system start from a \emph{passive} ensemble, represented by a density $\rho_0=f\circ h_{V_0}$ with respect to $\lambda_{V_0}$, for a non-negative, non-increasing function $f$ on $\R$ with $\int f\circ h_{V_0}\,\dd\lambda_{V_0}=1$, where $V_0=V(0)$.
\end{assumption}

Passive densities include canonical densities $Z^{-1}e^{-\beta h_{V_0}}$ with $\beta\ge0$ ($\beta>0$ when $\lambda(\F)=\infty$) whenever $Z$ is finite, and the uniform density on $\{h_{V_0}\le U\}$ for $U>U_{\min}(V_0)$. The singular microcanonical shell measure is not of this form. Passivity is a time-reversal-invariant condition; what is not time-reversal invariant is imposing it at the initial time of a process.

\begin{theorem}[Kelvin's principle, conditional on Assumption~\ref{ass:P}]\label{thm:kelvin}
Let $\rho_0=f\circ h_{V_0}$ be passive with $\int|h_{V_0}|\rho_0\,\dd\lambda_{V_0}<\infty$. Let $V(t)$ be a cyclic protocol, $V(\tau)=V(0)=V_0$, without additional forces, whose driven flow defines a bijection $\Psi$ of $\F_{V_0}$ up to null sets, and suppose $\int|h_{V_0}\circ\Psi|\,\rho_0\,\dd\lambda_{V_0}<\infty$. Then the mean work done on the system, $\overline W=U(\tau)-U(0)$, is non-negative:
\begin{equation}
\overline W=\int h_{V_0}\circ\Psi\,\rho_0\,\dd\lambda_{V_0}-\int h_{V_0}\,\rho_0\,\dd\lambda_{V_0}\ \ge\ 0 .
\end{equation}
\end{theorem}
\begin{proof}
Over a chart with a reference frame $\Xi$, the driven vector field is the sum of $\sum_i\dot V_iZ^\Xi_i$ and a time-dependent fibrewise Hamiltonian vector field. Hence, its evolution maps are symplectic between the fibres. Subdividing $[0,\tau]$ so that each piece of the protocol lies in one chart, and composing, shows that $\Psi$ is symplectic and hence preserves $\lambda=\lambda_{V_0}$. Let $h = h_{V_0}$. Since $h$ is bounded below by $U_{\min}(V_0)$ (Lemma~\ref{lem:basic}), we may shift $h$ by a constant to make it non-negative; as $\int\rho_0\,\dd\lambda=1$, this does not change $\overline W$, and $\rho_0$ remains a non-increasing function of the shifted $h$. By the layer-cake formula, $\rho_0=\int_0^\infty\mathbf 1_{A_s}\,\dd s$ with superlevel sets $A_s=\{f\circ h>s\}$ and indicator functions $\mathbf 1_{A_s}$. Since $f$ is non-increasing, each $A_s$ is a sublevel set of $h$, of the form $\{h<t_s\}$ or $\{h\le t_s\}$, so $h\le t_s$ on $A_s$ and $h\ge t_s$ on its complement; and $\lambda(A_s)\le1/s$ for $s>0$, since $\int\rho_0\,\dd\lambda=1$. By Tonelli's theorem, applied separately to the two finite non-negative integrals defining $\overline W$, and since $\Psi$ preserves $\lambda$,
\begin{equation*}
\overline W=\int_0^\infty\Bigl(\int_{\Psi(A_s)}h\,\dd\lambda-\int_{A_s}h\,\dd\lambda\Bigr)\dd s ,
\end{equation*}
where both inner integrals are finite for almost every $s$. For $B=\Psi(A_s)$, with $\lambda(B)=\lambda(A_s)<\infty$, $\int_Bh-\int_{A_s}h=\int_{B\setminus A_s}h-\int_{A_s\setminus B}h\ge t_s[\lambda(B\setminus A_s)-\lambda(A_s\setminus B)]=0$, by the bathtub principle; if $A_s$ is empty or the whole fibre, the difference is zero. So every integrand is non-negative.
\end{proof}

This is the classical counterpart of the passivity result of Pusz and Woronowicz for quantum systems~\cite{PuszWoronowicz1978}, and a classical argument is given by Allahverdyan and Nieuwenhuizen~\cite{Allahverdyan2002}.
 It does not follow from Hamiltonian dynamics alone, as the following proposition shows. Assume that there is a smooth involution $R$ of $\E$ that maps each fibre to itself, is anti-symplectic on each fibre (so that it preserves the Liouville measure), preserves $h$, and satisfies $R_*Z^\phys_i=Z^\phys_i$. In the chamber example, $R$ is momentum inversion. For spins, physical time reversal $\mathbf s_k\mapsto-\mathbf s_k$ changes the sign of $h$ unless the field is reversed too, so it is not of this form on $M=(0,\infty)$; the reflection $(s^x_k,s^y_k,s^z_k)\mapsto(s^x_k,-s^y_k,s^z_k)$ of every spin is. For the protocol $V(t)$, the reversed protocol is $\bar V(t)=V(\tau-t)$, and its driven flow is $\bar\Psi=R\Psi^{-1}R$. Write $R_\#$ for push-forward by $R$.

\begin{proposition}[Loschmidt]\label{prop:loschmidt}
Under the hypotheses of Theorem~\ref{thm:kelvin}, and with $R$ as above, start the reversed protocol from $\bar\rho_0=R_\#\Psi_\#\rho_0$, whose density is $\rho_0\circ\Psi^{-1}\circ R$. Then $\bar\rho_\tau=R_\#\rho_0=\rho_0$ and the mean work is $-\overline W\le0$, strictly negative whenever $\overline W>0$. The density $\bar\rho_0$ is not passive unless $\overline W=0$.
\end{proposition}
\begin{proof}
$R\Psi^{-1}R\,R\Psi=R$ gives $\bar\rho_\tau=R_\#\rho_0$, which equals $\rho_0$ because $\rho_0=f\circ h$, $h\circ R=h$ and $R$ preserves $\lambda$. Since $h\circ R=h$, the initial and final mean energies are exchanged, and both are finite. Since $\bar\Psi$ is a bijection of $\F_{V_0}$ up to null sets, all hypotheses of Theorem~\ref{thm:kelvin} hold for $\bar\rho_0$ and $\bar\Psi$, except possibly passivity. If $\bar\rho_0$ were passive, Theorem~\ref{thm:kelvin} would give $-\overline W\ge0$.
\end{proof}

Kelvin's principle is thus universal across Hamiltonian thermodynamic models, but conditional on preparations. Demanding passivity at the end of the process rather than at the beginning reverses Kelvin's principle. Assumption~\ref{ass:P} is less restrictive than the second law, and is not logically equivalent to it. It imposes conditions only on the system's initial density and allows fluctuations in which individual microstates lose energy. For non-cyclic processes, the bathtub argument of Theorem~\ref{thm:kelvin} gives an inequality for entropy.

\begin{corollary}[Entropy comparison]\label{cor:entropy}
Let the model be regular. For $V\in M$ and a cutoff energy $E$ with $U_{\min}(V)<E<U_{\max}(V)$, let $e(V,E)$ denote the mean energy of the uniform ensemble on $\{h_V\le E\}$, with respect to $\lambda_V$. Let $\rho_0$ be uniform on $\{h_{V_0}\le E_0\}$, with $U_{\min}(V_0)<E_0<U_{\max}(V_0)$. Consider a protocol $V:[0,\tau]\to M$ from $V_0$ to $V_1$, without additional forces, such that its driven flow $\Psi$ is a bijection $\F_{V_0}\to\F_{V_1}$ up to null sets. Assume that $\avg{h_{V_1}}_{\rho_\tau}$ is finite and lies in the range of $e(V_1,\cdot)$ (this is true for chambers). Then $e(V_1,\cdot)$ is strictly increasing, so there is a unique $E_1$ such that $e(V_1,E_1)=\avg{h_{V_1}}_{\rho_\tau}$, and $\Gamma(V_1,E_1)\ge\Gamma(V_0,E_0)$. Hence $S_f(V_1,E_1)\ge S_f(V_0,E_0)$ for every entropy scale $S_f=f(\Gamma)$ with $f$ strictly increasing.
\end{corollary}

\begin{proof}
As in the proof of Theorem~\ref{thm:kelvin}, $\Psi$ is symplectic, so it carries $\lambda_{V_0}$ to $\lambda_{V_1}$. Let $B=\Psi(\{h_{V_0}\le E_0\})$. Then $\rho_\tau$ is uniform on $B$ and $\lambda_{V_1}(B)=\Gamma(V_0,E_0)$. Let $E'$ be such that $\Gamma(V_1,E')=\Gamma(V_0,E_0)$; it exists by (G4a), since $0<\Gamma(V_0,E_0)<\lambda(\F)$. Applying the bathtub principle we obtain $\avg{h_{V_1}}_{\rho_\tau}\ge e(V_1,E')$. Representing $e$ in terms of $\Gamma$ we get $e(V,E)=E-\Gamma(V,E)^{-1}\int_{U_{\min}(V)}^E\Gamma(V,E'')\,\dd E''$, which yields $\partial_Ee=g\,\Gamma^{-2}\int_{U_{\min}(V)}^E\Gamma(V,E'')\,\dd E''>0$. Thus $E_1\ge E'$ and $\Gamma(V_1,E_1)\ge\Gamma(V_0,E_0)$. For chambers, as $E\to\infty$, $\Gamma(V_1,E)\sim c_N|\Q_{V_1}|E^{3N/2}$, where $|\Q_{V_1}|$ is the Lebesgue volume of the configuration space $\Q_{V_1}$ and $c_N$ is as in Lemma~\ref{lem:Gamma}. This implies that the image of $e(V_1,\cdot)$ is $(U_{\min}(V_1),\infty)$.
\end{proof}

Here $E_0$ and $E_1$ represent cutoffs, not average energies. Liouville's theorem conserves the fine-grained Gibbs entropy; the corollary says that the uniform sublevel density at the final controls with the same mean energy has at least as much, since the Gibbs entropy of a uniform density on a set of Liouville volume $\Gamma$ is $k_B\ln(\Gamma/\Gamma_\refv)$. This is a comparison in the spirit of Jaynes~\cite{Jaynes1965}. Campisi~\cite{Campisi2008} also proves a related result in quantum mechanics: for initial states whose probabilities decrease with energy, the mean volume entropy does not decrease. No actual relaxation process is provided.

\subsection{From the microscopic to the macroscopic representation}

Kelvin's principle refers to ensembles on the fibres of $\E$. Its image in Roberts's bundle expresses a property of the curvature orientation. Let $\sigma$ be a \emph{slice}, i.e., an assignment $(V,U)\mapsto\sigma(V,U)$ of an ensemble on $\F_V$ of average energy $U$ (as in Proposition~\ref{prop:riesz}(c)), with respect to which the $\Fo_i$ are integrable. Its forces are $P^\sigma_i=-\int\Fo_i\,\dd\sigma(V,U)$ and its heat form is $\xi_\sigma=\dd U+\sum_iP^\sigma_i\,\dd V_i$. A process of an insulated system, with $P_\nc=0$ and satisfying the hypotheses of Proposition~\ref{prop:process}, is \emph{represented} by $\sigma$ if $\avg{\Fo_i}_{\rho_t}=-P^\sigma_i(c(t))$ for all $t$. From Eq.~\eqref{eq:Udot}, $\xi_\sigma(\dot c)=0$, so $c$ is the horizontal lift of $V(t)$ for $\ker\xi_\sigma$. This is the macroscopic embedding of the process: a curve in $P$ determined by the microscopic transport. Representation is a closure hypothesis, like local equilibrium, and it holds with $\sigma=\mu^\mc$ under tracking.

Set $\alpha_\sigma=\xi_\sigma/T$, with entropy $S=k_B\ln(\Gamma/\Gamma_\refv)$ and temperature $T=\Gamma/(k_Bg)$, and let $F_\sigma=\dd\alpha_\sigma$. When $\alpha_\sigma$ is invariant under the $\R$-action of Theorem~\ref{thm:roberts}(v), $F_\sigma$ is Roberts's curvature of the principal connection $\alpha_\sigma$; Stokes' theorem, used below, does not need this. Then $\alpha_\sigma=\dd S+\sum_i(P^\sigma_i-P_i)T^{-1}\dd V_i$, and $F_\sigma$ is zero for $\sigma=\mu^\mc$.

\begin{proposition}[Sign of the integrated curvature]\label{prop:sign}
Let a cyclic protocol at $V_0$, satisfying the hypotheses of Theorem~\ref{thm:kelvin} and started from a passive ensemble of mean energy $U_1$, be represented by a slice $\sigma$ for which $\alpha_\sigma$ is of class $C^1$ near the lift. Let $p_1=(V_0,U_1)$ and $p_2=(V_0,U_2)$ be the endpoints of the horizontal lift of the protocol for $\ker\xi_\sigma$. Let $\Sigma$ be a two-chain whose oriented boundary is the lift followed by the fibre segment from $p_2$ to $p_1$. Then
\begin{equation}
S(p_2)-S(p_1)=-\int_\Sigma F_\sigma\ \ge\ 0 .
\end{equation}
\end{proposition}
\begin{proof}
By Stokes' theorem, $\int_\Sigma F_\sigma = \int_{\partial \Sigma} \alpha_\sigma$. Since the pullback of $\alpha_\sigma$ to the horizontal lift vanishes and its pullback to the fibre segment is $\dd S$, $\int_\Sigma F_\sigma=S(p_1)-S(p_2)$. According to Theorem~\ref{thm:kelvin}, $U_2-U_1=\overline W\ge0$, and since $S$ is increasing in $U$, $S(p_2)\ge S(p_1)$.
\end{proof}

The equality of the statement is the geometric version of the Clausius theorem given in Ref.~\onlinecite{RobertsHeatGauge}, which depends solely on the geometric setup. On the other hand, the inequality statement relies on Assumption~\ref{ass:P}. With one control on a simply connected $M$, the horizontal lift of a cyclic protocol retraces itself, so $U_2=U_1$; a cyclic process with one control and $\overline W>0$ is then represented by no slice, and the proposition has content only for $m\ge2$. Projecting $\Sigma$ to $M$ shows that $\Sigma$ exists only if the loop $V(t)$ is null-homologous in $M$. Around a loop that is not, $S(p_2)\ge S(p_1)$ still follows from Theorem~\ref{thm:kelvin}, but it has no curvature representation.

\section{Two models}\label{sec:models}

\subsection{Confined particles}\label{sec:chambers}

Take $N\ge1$ particles with masses $m_k>0$, positions $\rr_k\in\R^3$ and momenta $\pp_k\in\R^3$. They are divided into $C$ chambers by a fixed partition $\{1,\dots,N\}=B_1\sqcup\dots\sqcup B_C$ into non-empty blocks, and $b(k)$ denotes the chamber of particle $k$. At $V\in M$, chamber $b$ occupies a bounded, open, connected domain $D_b(V)\subset\R^3$, and distinct chambers are disjoint. Write $\D_b=\{(V,x):x\in D_b(V)\}$ and $\bar\D_b$ for the same set with $x$ in the closure of $D_b(V)$; for $K\subset M$, write $\D_b|_K=\D_b\cap(K\times\R^3)$, and similarly $\bar\D_b|_K$.

\begin{assumption}[Smoothly varying chambers]\label{ass:chambers}
For each $b$, $\bar\D_b$ is an embedded $(m+3)$-dimensional submanifold with boundary of $M\times\R^3$, with interior $\D_b$ and boundary $\partial\D_b=\{(V,x):x\in\partial D_b(V)\}$. The projection $\bar\D_b\to M$ is proper, and its restriction to $\partial\D_b$ is a submersion.
\end{assumption}

\begin{assumption}[Confinement]\label{ass:confinement}
The Hamiltonian is
\begin{equation}
h(V,\rr,\pp)=\sum_{k=1}^N\frac{|\pp_k|^2}{2m_k}+\Phi(V,\rr),\qquad \Phi(V,\rr)=\sum_{k<l}u(|\rr_k-\rr_l|)+\sum_kw_{b(k)}(V,\rr_k).
\end{equation}
Each wall potential $w_b\in C^\infty(\D_b)$ is bounded below on $\D_b|_K$ for every compact $K\subset M$, and it confines: for every compact $K$ and $c\in\R$, the set $\{(V,x)\in\D_b:V\in K,\ w_b(V,x)\le c\}$ is compact. The pair potential $u\in C^\infty((0,\infty))$ is bounded below, and either $u(|\cdot|)$ extends smoothly to $\R^3$ or $u(s)\to+\infty$ as $s\to0^+$.
\end{assumption}

The configuration space at $V$ is $\Q_V=\{\rr:\rr_k\in D_{b(k)}(V)\}\setminus\Delta$, where $\Delta$ is the set of configurations with $\rr_k=\rr_l$ for some $k\neq l$ if $u$ is singular and empty otherwise. The phase space is $\F_V=T^*\Q_V$, with its canonical symplectic form $\Omega_V$; it is connected, since each $D_b(V)$ is connected and $\Delta$ has codimension $3$; and $\E=\{(V,\rr,\pp):\rr\in\Q_V\}\subset M\times\R^{6N}$, an open subset whose fibre changes with $V$. Let $\partial^\lab_{V_i}$ denote $\partial/\partial V_i$ at fixed $(\rr,\pp)$. The \emph{laboratory connection} has horizontal lifts $\partial^\lab_{V_i}$; it is the physical connection, and the force observables are the wall forces $\Fo_i=\partial^\lab_{V_i}h=\sum_k\partial_{V_i}w_{b(k)}(V,\rr_k)$, so that $-\Fo_i$ are the generalised forces the gas exerts on the walls. If $\partial D_b(V)=\{x:\vartheta_b(V,x)=0\}$ locally for a defining function $\vartheta_b$, with $\nabla_x\vartheta_b$ pointing outward, write $n$ for the outward unit normal and $v^b_{n,i}=-\partial_{V_i}\vartheta_b/|\nabla_x\vartheta_b|$ for the normal velocity of the wall.

\begin{lemma}\label{lem:chamberbasic}
Under Assumptions~\ref{ass:chambers}--\ref{ass:confinement}, $\E$ is open in $M\times\R^{6N}$, $\Pi$ is a surjective submersion, and $(\Pi,h)$ is proper, with compact preimages $\varepsilon^{-1}(K\times(-\infty,c])$ for every compact $K\subset M$ and every $c\in\R$. So, \ref{G2} holds, $h_V$ being non-constant.
\end{lemma}
\begin{proof}
Each set $\{(V,\rr):(V,\rr_k)\in\D_{b(k)}\}$ is open, the finite intersection is open, and removing the closed set $M\times\Delta$ leaves it open; its product with the momentum space $\R^{3N}$ is $\E$, which is therefore open. $\Pi$ is the restriction of a projection to an open set, and is surjective because each $D_b(V)$ is non-empty and open, so that distinct positions can be chosen in it. Fix a compact $K\subset M$ and $c\in\R$, with $w_-$, $u_-$ lower bounds of the wall potentials over $K$ and of the pair potential. If $V\in K$ and $h\le c$, then each kinetic term is bounded, each $w_{b(k)}(V,\rr_k)\le c-(N-1)w_--\tbinom N2u_-$, so $(V,\rr_k)$ lies in a compact subset $C_k$ of $\D_{b(k)}$, and if $u$ is singular, $|\rr_k-\rr_l|\ge\delta>0$ for $k\neq l$. So $\{V\in K,h\le c\}$ is closed in $\E$ and contained in the compact subset of $\E$ given by $(V,\rr_k)\in C_k$ for every $k$, bounded momenta and, if $u$ is singular, $|\rr_k-\rr_l|\ge\delta$ for $k\neq l$, hence compact.
\end{proof}

\begin{proposition}[Local triviality, and why it needs comparison maps]\label{prop:triv}
Assume~\ref{ass:chambers}--\ref{ass:confinement}.
\begin{enumerate}[label=(\alph*),leftmargin=2em]
\item Every $V_0\in M$ has a neighbourhood $\mathcal N$ and smooth maps $\chi_b:\mathcal N\times D_b(V_0)\to\R^3$ such that $\chi_b(V,\cdot)$ is a diffeomorphism of $D_b(V_0)$ onto $D_b(V)$ and $\chi_b(V_0,\cdot)=\mathrm{id}$. The map
\begin{equation}\label{eq:Xi}
\Xi(V,\rref,\pref)=\Bigl(V,\ \bigl(\chi_{b(k)}(V,\rref_k)\bigr)_k,\ \bigl(D\chi_{b(k)}(V,\rref_k)^{-\top}\pref_k\bigr)_k\Bigr)
\end{equation}
of reference positions $\rref_k$ and reference momenta $\pref_k$, with $D\chi$ the spatial Jacobian matrix, $D\chi_b=\partial\chi_b/\partial\rref$, is a diffeomorphism $\mathcal N\times\F_{V_0}\to\Pi^{-1}(\mathcal N)$ which restricts to symplectomorphisms of fibres: a reference frame with reference phase space $\F_{V_0}$. Since $M$ is connected, composing with a fixed cotangent lift $\F_{V_*}\to\F_{V_0}$ of a product of chamber diffeomorphisms, for a fixed $V_*\in M$, gives all these frames the common reference phase space $\F=\F_{V_*}$. So~\ref{G1} holds, with structure group $\prod_b\mathrm{Diff}(D_b(V_{*}))$ acting by cotangent lifts.
\item The frame connection of $\Xi$ has horizontal lifts
\begin{equation}\label{eq:adapted}
Z_i=\partial^\lab_{V_i}+X_{J_i},\qquad J_i=\sum_k\pp_k\cdot\zeta^{b(k)}_i(V,\rr_k),
\end{equation}
where $\zeta^b_i(V,\chi_b(V,\rref))=\partial_{V_i}\chi_b(V,\rref)$ is the velocity field of the deformation. In particular, the laboratory connection is Hamiltonian, and~\ref{G3} holds provided the driven flow exists.
\item The laboratory connection is complete if and only if no $D_b(V)$ depends on $V$. A connection that is, over each chart, of the form~\eqref{eq:adapted}, constructed from fields $\zeta^b_i$ on $\D_b$ that extend smoothly to $\bar\D_b$, is called \emph{adapted}. An adapted connection is complete if and only if $\zeta^b_i\cdot n=v^b_{n,i}$ on every $\partial D_b(V)$.
\end{enumerate}
\end{proposition}

\begin{proof}
\begin{itemize}
    \item[(a)] Work in a coordinate ball $\mathcal N$ around $V_0$, identified with a ball in $\R^m$ by the chart. Since $\bar\D_b\to M$ is a submersion on the interior and on the boundary, near each point of $\bar\D_b|_{\mathcal N}$ there is a vector field $Y_i=\partial_{V_i}+\zeta_i\cdot\partial_x$ tangent to $\partial\D_b$ wherever it meets it. Such fields form an affine space and can therefore be glued together into fields on $\bar\D_b|_{\mathcal N}$ via a partition of unity. For $V\in\mathcal N$, lift the segment $s\mapsto V_0+s(V-V_0)$, $s\in[0,1]$, by solving $\dot x=\sum_i(V-V_0)_i\zeta_i(V_0+s(V-V_0),x)$. The tangency ensures the boundary is invariant, and properness ensures that a solution exists on $[0,1]$. Set $\chi_b(V,x_0)=x(1)$; the reversed flow gives a smooth inverse. Particles in one chamber use the same injective map, so the product map $\prod_kD_{b(k)}(V_0)\to\prod_kD_{b(k)}(V)$ carries $\Delta$ onto $\Delta$, and therefore restricts to a diffeomorphism of $\Q_{V_0}$ onto $\Q_V$.
    The momentum part is the cotangent lift, which is symplectic. Composing such frames along a path from $V_*$ to $V_0$ that is covered by finitely many such balls yields the cotangent lift $\F_{V_*}\to\F_{V_0}$ stated. Transition maps are cotangent lifts of products of chamber diffeomorphisms, whose velocity fields have generators $\sum_k\pp_k\cdot\zeta^{b(k)}(\rr_k)$, smooth jointly in $V$ and the microstate, with $\zeta^b$ the velocity fields of the chamber diffeomorphisms; so these velocity fields are Hamiltonian.

    \item[(b)] Along the frame lift $Z^\Xi_i$, that is, along $\partial_{V_i}$ at fixed $(\rref,\pref)$, $\dot\rr_k=\zeta^{b(k)}_i(V,\rr_k)$, and differentiating $\pp_k=D\chi_{b(k)}^{-\top}\pref_k$ gives $\dot\pp_k=-(D_{\rr}\zeta^{b(k)}_i)^\top\pp_k$. These are the components of $X_{J_i}$, so $Z^\Xi_i=\partial^\lab_{V_i}+X_{J_i}$. Hence $\partial^\lab_{V_i}=Z^\Xi_i+X_{-J_i}$, and the laboratory connection is Hamiltonian.

    \item[(c)] If no domain depends on $V$, then $\E=M\times\F$ and $(c(t),\rr,\pp)$ lifts every curve. Conversely, if some $D_b(V)$ varies, some normal velocity $v^b_{n,i}(V_0,x_0)\neq0$ at a boundary point $x_0$ (otherwise $\partial\D_b$ would be invariant under the flows of $\partial_{V_i}$). Take the wall to move inwards along $c(t)=V_0+te_i$, where $e_i$ is the $i$-th coordinate vector, replacing $V_i$ by $-V_i$ if $v^b_{n,i}(V_0,x_0)>0$. For $x$ inside at distance $\delta$ from $x_0$ along the inward normal, $\vartheta_b(c(t),x)$ becomes positive at $t=O(\delta)$, and the laboratory lift through a configuration with $\rr_k=x$ for some $k\in B_b$ leaves $\E$. For Eq.~\eqref{eq:adapted}, transport moves each particle by the flow of $Y_i=\partial_{V_i}+\zeta^b_i\cdot\partial_x$, and momenta by a linear equation. The condition $\zeta^b_i\cdot n=v^b_{n,i}$ is tangency of $Y_i$ to $\partial\D_b$. If it holds, then transport is complete: by properness of $\bar\D_b\to M$, the particle paths over a compact interval stay in a compact subset of $\bar\D_b$, so they exist throughout it and, by tangency, stay in $\D_b$; by uniqueness of solutions, distinct particles in one chamber never coincide; and the linear momentum equation has global solutions; if it fails at a boundary point, then interior points nearby leave $\D_b$ in finite time along $c$ or its reverse.
\end{itemize}
\end{proof}

Part (c) is the sense in which comparison maps are necessary for chambers. The laboratory connection is necessarily incomplete the moment a wall moves, and a complete connection of the form~\eqref{eq:adapted} has to carry each particle at a wall with the normal velocity of the adjacent wall. Complete adapted connections do exist globally, via gluing the frame connections of part (a) with a partition of unity on $M$; the resulting glued connection, a one-form $v\mapsto\zeta^b(v)$ on $M$ with values in vector fields on the chambers, will satisfy the affine boundary condition. One such connection is used as $\Hc^0$ in the definition of $\Cc_{\rm can}$ (Sec.~\ref{sec:ens}).

\begin{example}[A bundle that is not globally trivial]\label{ex:braid}
A fixed ball in $\R^3$ contains two identical rigid spherical obstacles, disjoint and strictly inside the ball, whose centres are the work configuration, so $M$ is the open manifold of such unordered pairs. The chamber $D(V)$ is the ball with the obstacles removed and can contain either one particle or $N$ particles with a non-singular pair potential. Over a loop that exchanges the obstacles, $\E$ is not a product. The monodromy does in fact permute the two classes that generate the second homology group $H_2(D(V))\cong\mathbb Z^2$, which are carried by small spheres around the obstacles, and so acts non-trivially on $H_2(\F_V)$.
\end{example}
\begin{proof}[Verification]
The fibre $\F_V$ deformation retracts onto its zero section $D(V)^N$, and by the K\"unneth formula, since $H_0(D(V))\cong\mathbb Z$ and $H_1(D(V))=0$, $H_2(D(V)^N)$ is the direct sum of $N$ copies of $H_2(D(V))$. The restriction of $\E$ to the exchange loop is the mapping torus of the cotangent lift of $\psi^{\times N}$, where $\psi$ is a diffeomorphism of $D(V)$, the exchange map, defined up to isotopy, and $\psi_*$ swaps the generators of $H_2(D(V))$. So the monodromy swaps the two generators in each of the $N$ summands of $H_2(\F_V)$. A product would have monodromy isotopic to the identity and act trivially on homology.
\end{proof}

\emph{Wall-generated comparisons.} The \emph{wall class} $\Cc_{\rm wall}$ adds to the generators of a complete adapted connection $\Hc^0$ the generators $J_{i}=\sum_k\pp_k\cdot\zeta^{b(k)}_{i}(V,\rr_k)$ of spatial comparison maps (differences between complete adapted connections), for vector fields $\zeta^b_{i}$ on the chambers, one for each coordinate $V_i$ and extending smoothly to $\bar\D_b$, with $\zeta^b_{i}\cdot n=0$ on the walls. These keep completeness by Proposition~\ref{prop:triv}(c). Every invariant ensemble on a class gives the same averaged work throughout $\Cc_{\rm wall}$, by Theorem~\ref{thm:gauge}. The converse is not true.

\begin{example}[Wall-class independence without stationarity]\label{ex:wall}
Fix $V$ and a regular value $U>U_{\min}(V)$ of $h_V$, and let $\mu_0=\mu^\mc_{V,U}$. Pick one Cartesian momentum component $p_j$ (with conjugate position $q_j$ and mass $m_j$, the mass of the particle it belongs to). Choose a bound $p_*>\max_{\Lc_V(U)}|p_j|$ and a strength $0<\eta<1$, and set $\dd\mu_\eta=(1+\eta\,p_j/p_*)\,\dd\mu_0$, an ensemble on the same class, absolutely continuous with respect to $\mu_0$. For a wall generator $J$,
\begin{equation}
\pb hJ=\sum_k\nabla_{\rr_k}\Phi\cdot\zeta_k-\sum_k\frac{\pp_k}{m_k}\cdot(D\zeta_k)^{\!\top}\pp_k
\end{equation}
is even in $\pp$, where $\zeta_k=\zeta^{b(k)}(V,\rr_k)$ and $\Phi$ is the potential of Assumption~\ref{ass:confinement}. So $\int\pb hJ\,\dd\mu_\eta=\int\pb hJ\,\dd\mu_0=0$. Any function of position (in particular any wall force) has the same mean under $\mu_\eta$ as it does under $\mu_0$. By Eq.~\eqref{eq:drift} with $G=q_j$, $\frac{\dd}{\dd t}|_0\avg{q_j}=\eta\avg{p_j^2}_{\mu_0}/(m_jp_*)>0$, where $\avg{p_j^2}_{\mu_0}>0$ because $U>U_{\min}(V)$, so $\mu_\eta$ is not stationary: the centre of mass of the gas begins to move at fixed controls, since the other momentum components have zero mean under $\mu_\eta$. A wall force may drift as well, at the initial rate $\frac{\dd}{\dd t}|_0\avg{\Fo_i}=\eta\avg{p_j^2\,\partial_{q_j}\Fo_i}_{\mu_0}/(m_jp_*)$, as in an asymmetric chamber, but need not: if the chambers, $h$ and the force are invariant under $(\rr,\pp)\mapsto(-\rr,-\pp)$, then the force will have its equilibrium mean for all time. Ergodicity is of no relevance.
\end{example}

\begin{proof}[Verification]
$\mu_0$ is invariant under $\pp\mapsto-\pp$ and, more generally, under a sign change of any single momentum component, as $h$ is even in each component of $\pp$ and these maps preserve $\lambda_V$, and hence the odd term $\eta\,p_j/p_*$ of the weight integrates to zero against even functions. Positivity holds since $|\eta p_j/p_*|<1$ on the shell, and normalisation follows from $\int p_j\,\dd\mu_0=0$. The bracket is a consequence of $\partial_{\pp_k}J=\zeta_k$ and $\partial_{\rr_k}J=(D\zeta_k)^\top\pp_k$. For the drift, $\pb{q_j}h=p_j/m_j$, and $\pb{\Fo_i}h=\sum_lp_l\,\partial_{q_l}\Fo_i/m_l$; the sign changes of single components give $\avg{p_lp_j}_{\mu_0}=0$ for $l\neq j$. In the symmetric case, the flow commutes with the symplectic map $(\rr,\pp)\mapsto(-\rr,-\pp)$, which preserves $\mu_0$, and $\int p_j\,\Fo_{i}\circ\Psi_t\,\dd\mu_0=0$ for all $t$.
\end{proof}

\emph{Phase volume and regularity.} Let $c_N$ be the volume of the ellipsoid $\{\pp:\sum_k|\pp_k|^2/2m_k\le1\}\subset\R^{3N}$.

\begin{lemma}[Phase volume]\label{lem:Gamma}
$\Gamma(V,U)=c_N\int_{\Q_V}(U-\Phi(V,\rr))_+^{3N/2}\,\dd^{3N}\rr$, where $(\cdot)_+=\max(\cdot,0)$.
Moreover, $U_{\max}(V)=\infty$, $\Gamma\in C^{k_N}(P)$ with $k_N=\lceil3N/2\rceil-1$, $g>0$ on $P$, and $U\mapsto\Gamma(V,U)$ is a strictly increasing bijection of $(U_{\min}(V),\infty)$ onto $(0,\infty)$. The bound $k_N$ is sharp for every $N$: if $\Phi_V=\Phi(V,\cdot)$ has a plateau, a level set $\{\Phi_V=U_0\}$ of positive volume, at a level $U_0>U_{\min}(V)$, then $\partial_U^{k_N}\Gamma$ is not differentiable at $U_0$. Near any $(V,U)\in P$ such that $U$ is not a critical value of $\Phi_V$, $\Gamma$ is $C^\infty$.
\end{lemma}
\begin{proof}
For fixed $\rr$, the momentum set $\{\pp:h(V,\rr,\pp)\le U\}$ is an ellipsoid of volume $c_N(U-\Phi)_+^{3N/2}$, or a point or empty, of volume zero, when $\Phi(V,\rr)\ge U$, and Fubini gives the formula. Let $a=3N/2$. The function $s\mapsto s_+^a$ is of class $C^{\lceil a\rceil-1}$. For $(V,U)$ in a compact neighbourhood of a point $(V_0,U_0)\in P$, substitute $\rr=\chi(V,\rref)$, with $\chi$ the product of the maps $\chi_{b(k)}$ of a reference frame around $V_0$ (Proposition~\ref{prop:triv}(a)), so as to integrate over the fixed space $\Q_{V_0}$ with the smooth Jacobian factor $|\det D\chi|$. By Lemma~\ref{lem:chamberbasic}, for these $(V, U)$ the region $\{\Phi\le U\}$ is a compact subset of the configuration bundle, so the integrand is $C^{k_N}$ with support in a fixed compact set of $\Q_{V_0}$, and $\Gamma\in C^{k_N}$. Then $g=c_Na\int(U-\Phi)_+^{a-1}\dd^{3N}\rr>0$ above $U_{\min}$, $\Gamma\to0$ as $U\downarrow U_{\min}$, and $\Gamma\to\infty$ as $U\to\infty$. Sharpness: $\partial_U^{k_N}\Gamma=c\int(U-\Phi)_+^{a-k_N}\dd^{3N}\rr$ for a constant $c>0$, with $a-k_N\in\{1,\tfrac12\}$. For $N$ even its one-sided $U$-derivatives are $c|\{\Phi\le U\}|$ and $c|\{\Phi<U\}|$, where $|\cdot|$ denotes Lebesgue volume in $\R^{3N}$, which differ at a plateau. For $N$ odd, the plateau contributes $c|\{\Phi=U_0\}|(U-U_0)_+^{1/2}$ and the right difference quotient diverges, since the contribution of the rest of the integral is non-decreasing in $U$. Plateaus occur, for example, in a single chamber where the wall potential vanishes on a region large enough to contain $N$ particles both at mutual distances beyond the finite range of a pair potential that is somewhere negative, and with a single pair at a distance where $u<0$; then $U_{\min}(V)<0$ lies below the plateau level $0$. For $N=1$, a wall potential that is constant on an open set, at a level above its minimum, gives a plateau. Away from critical values of $\Phi_V$, which are the critical values of $h_V$, $\varepsilon$ is a proper submersion and $\Gamma$ is smooth, by Ehresmann's fibration theorem and the coarea formula.
\end{proof}

\begin{lemma}[Shell measures at every energy]\label{lem:shell}
Let $d=3N\ge3$, $\bar m=\prod_km_k^{3/2}$, and $\pp_U(\rr,\theta)_k=\sqrt{2m_k(U-\Phi_V(\rr))}\,\theta_k$ for $\Phi_V(\rr)\le U$ and for $\theta=(\theta_k)_k$ in the unit sphere $S^{d-1}\subset\R^{3N}$, with $\theta_k\in\R^3$, with surface measure $\varsigma$. For every continuous function $A$ on $\E$ and every $U>U_{\min}(V)$,
\begin{equation}
\partial_U\!\int_{\{h_V\le U\}}\!A\,\dd\lambda_V=\bar m\!\int_{\{\Phi_V<U\}}\!\bigl(2(U-\Phi_V)\bigr)^{\frac{d-2}{2}}\!\int_{S^{d-1}}\!A\bigl(\rr,\pp_U(\rr,\theta)\bigr)\,\dd\varsigma(\theta)\,\dd^{3N}\rr .
\end{equation}
Dividing by $g$ defines an invariant probability measure $\mu^\mc_{V,U}$ on $\Lc_V(U)$ for every $U>U_{\min}(V)$ (including the critical values), which is equal to $\nu_{V,U}/g$ at regular values. So the chamber model is regular.
\end{lemma}
\begin{proof}
Rescale $\pp_k=\sqrt{m_k}\,\mathbf v_k$, with $\mathbf v=(\mathbf v_k)_k\in\R^{3N}$, and use polar coordinates $\mathbf v=\sqrt{2s}\,\theta$ with kinetic energy $s\ge0$, so that $\int_{\{h\le U\}}A\,\dd\lambda=\int\dd^{3N}\rr\int_0^{(U-\Phi)_+}\phi(\rr,s)\,\dd s$ with $\phi(\rr,s)=\bar m(2s)^{(d-2)/2}\int_{S^{d-1}}A\bigl(\rr,(\sqrt{2m_ks}\,\theta_k)_k\bigr)\,\dd\varsigma(\theta)$. Since $d\ge3$, $\phi$ is continuous and vanishes at $s=0$, so dominated convergence and Fubini give the derivative, which is continuous in $(V, U)$ (after the substitution $\rr=\chi(V,\rref)$ of the proof of Lemma~\ref{lem:Gamma}). Since $h_V(\rr,\pp_U(\rr,\theta))=U$, the functional is positive, depends only on $A|_{\Lc_V(U)}$, and is equal to $g$ for $A=1$ (Lemma~\ref{lem:Gamma}). Every continuous function on the compact shell extends to $\E$ by the Tietze extension theorem, so it is a positive functional on $C(\Lc_V(U))$, and by the Riesz theorem (Proposition~\ref{prop:riesz}(a)) it is $g$ times a probability measure. At regular values, it coincides with $\nu_{V, U}$, by the coarea formula. Invariance follows from $\int_{\{h\le U\}}\pb hG\,\dd\lambda=0$ (proof of Lemma~\ref{lem:helmholtz}), for $G\in C_c^\infty(\F_V)$ and every $U$: differentiating in $U$ by the formula above, applied at fixed $V$ to $A=\pb hG$, gives $\int\pb hG\,\dd\mu^\mc_{V,U}=0$, and the argument of Theorem~\ref{thm:gauge}, applied to $G\circ\Psi_t$, then gives invariance. Together with Lemma~\ref{lem:Gamma}, this is regularity.
\end{proof}

\begin{lemma}[Kinetic temperature]\label{lem:kinetic}
For every $(V,U)\in P$ and every momentum component $p_j$, $g\avg{p_j\,\partial_{p_j}h}_{V,U}=\Gamma$. Hence the \emph{kinetic temperature}, defined by $k_BT_\kin:=2\avg K_{V,U}/(3N)$ with kinetic energy $K=\sum_k|\pp_k|^2/2m_k$, equals $\Gamma/(k_Bg)$, and $T_f=T_\kin$ in Theorem~\ref{thm:roberts}(iii) is equivalent to $S_f=k_B\ln(\Gamma/\Gamma_\refv)$ for some constant $\Gamma_\refv>0$.
\end{lemma}
\begin{proof}
At fixed $\rr$, $\{K\le s\}$ is a ball in rescaled momenta $\mathbf v$ (proof of Lemma~\ref{lem:shell}), of $\pp$-volume $c_Ns^a$, with $a=3N/2$, and by symmetry among the $3N$ components $\int_{\{K\le s\}}p_j^2/m_j\,\dd\pp=c_Ns^{a+1}/(a+1)$, where $m_j$ is the mass of the particle carrying $p_j$. With $s=(U-\Phi)_+$, integration over $\rr$ and differentiation in $U$ give $g\avg{p_j\partial_{p_j}h}=\Gamma$, the derivative being identified with $g\avg{p_j\partial_{p_j}h}$ by Lemma~\ref{lem:shell}, applied to $A=p_j\partial_{p_j}h=p_j^2/m_j$. Then $T_f=T_\kin$ if and only if $f'(\Gamma)=k_B/\Gamma$, that is, $f=k_B\ln(\,\cdot\,/\Gamma_\refv)$ for a constant $\Gamma_\refv>0$.
\end{proof}

\begin{example}[Ideal gas from smooth walls]\label{ex:gas}
Let $N$ non-interacting particles occupy a single chamber $D(V)=L\,D_1$, for $V\in M=(0,\infty)$, the dilation by $L=(V/|D_1|)^{1/3}$ of a smoothly bounded domain $D_1$ of volume $|D_1|$, under a wall potential $w(V,x)=\hat w(x/L)$ with a smooth $\hat w\ge0$ confining to $D_1$. Substituting $\rr=L\mathbf s$ gives exactly $\Gamma(V,U)=(V/|D_1|)^N\gamma(U)$, with $\gamma$ the phase volume at $V=$$|D_1|$, so the pressure is $P=N\gamma/(V\gamma')$. As $\hat w$ tends to a hard wall, that is, $\hat w\to0$ pointwise on $D_1$ while confining, $\gamma\to c_N|D_1|^NU^{3N/2}$ along with its derivative, for $U>0$, and in the limit $T=2U/(3Nk_B)$, $P=Nk_BT/V$, $\xi=\dd U+(2U/3V)\,\dd V$. The entropy shift $U\mapsto e^{2r/(3Nk_B)}U$ preserves $\ker\xi$; the energy shift $U\mapsto U+r$ (where $U+r>0$) changes the adiabatic slope by $-2r/(3V)$. Taking the limit of $\Gamma$ avoids the impulsive forces of a literal hard wall, which Lemma~\ref{lem:helmholtz} does not deal with.
\end{example}

\subsection{A paramagnet}\label{sec:magnet}

Consider $N$ classical spins, unit vectors $\mathbf s_k=(s^x_k,s^y_k,s^z_k)\in S^2$, each sphere carrying its area form as a symplectic form, so that $\F=(S^2)^N$ with $\lambda(\F)=(4\pi)^N$. The work configuration is a field $B\in M=(0,\infty)$, $\E=M\times\F$, and
\begin{equation}
h=-B\,\mathfrak m,\qquad \mathfrak m=\sum_{k=1}^Ns^z_k ,
\end{equation}
where $\mathfrak m$ is the total magnetisation observable. The physical connection is the product connection, so $\Fo=\partial_Bh=-\mathfrak m$, and $P_B=\avg{\mathfrak m}$ is the mean magnetisation. There are no walls, and no comparison maps are needed to trivialise $\E$ or to make the physical connection complete. \ref{G1} holds with the global product frame, and \ref{G2} and~\ref{G3} hold trivially, the fibres being compact. By Archimedes' theorem, $s^z_k$ is uniform on $[-1,1]$ under the area measure, so
\begin{equation}
\Gamma(B,U)=(4\pi)^N\,\Pr\Bigl(\sum_{k=1}^N\theta_k\ge-U/B\Bigr),\qquad -NB<U<NB,
\end{equation}
with $\theta_k$ independent random variables uniform on $[-1,1]$. This is a piecewise polynomial in $U/B$ of class $C^{N-1}$ with $g>0$ on $P$, tending to $0$ as $U\downarrow-NB$ and to $(4\pi)^N$ as $U\uparrow NB$, so (G4a) holds for $N\ge2$; for $N=1$, $\Gamma=2\pi(1+U/B)$ is smooth on $P$, and (G4a) holds as well. Condition (G4b) holds on all of $P$, including the finitely many critical energies $U=B(N-2j)$, $j=1,\dots,N-1$. In the coordinates $(s^z_k,\varphi_k)$ of Archimedes' theorem, in which $\lambda=\prod_k\dd s^z_k\,\dd\varphi_k$, we have $\int_{\{h_B\le u\}}A\,\dd\lambda=\int_{[-1,1]^N}\mathbf 1\{\sum_kz_k\ge-u/B\}\,\bar A(B,z)\,\dd^Nz$ for every continuous function $A$ on $\E$, where $\bar A(B,z)$, the integral of $A$ over the angles at $s^z_k=z_k$, is continuous. Its $u$-derivative is $B^{-1}\int\bar A\bigl(B,z',-u/B-\sum_{k<N}z_k\bigr)\,\mathbf 1\{|u/B+\sum_{k<N}z_k|\le1\}\,\dd^{N-1}z'$, with $z'=(z_1,\dots,z_{N-1})$ (for $N=1$, $B^{-1}\bar A(B,-u/B)$), which is continuous in $(B,u)$ by dominated convergence. As in the proof of Lemma~\ref{lem:shell}, it is $g$ times the integral of $A$ against an invariant probability measure on the shell, equal to $\nu_{B,u}/g$ at regular values. So the paramagnet is regular.

Since the spin system rotates around the $z$-axis during the flow, each $s^z_k$ is conserved, and the flow is not ergodic on the shells for $N\ge2$. Although this means Corollary~\ref{cor:mc} cannot be applied, it is not required for this analysis. Every ensemble on $\F_B$ of mean energy $U$ has $\avg{\mathfrak m}=-U/B$. So $P_B=-U/B$ for every assignment, and $\xi^\mu=\xi=\dd U-(U/B)\,\dd B$. The adiabats are $U/B=$ const, that is, constant mean magnetisation, and $S=k_B\ln\Gamma$ is a function of $U/B$ alone, as in adiabatic demagnetisation. One energy is sufficient for every preparation, and the criterion of Sec.~\ref{sec:curv} holds exactly. The phase volume is bounded by $(4\pi)^N$, so $k_B\ln\Gamma$ is bounded above, and the shift $S\mapsto S+r$ is not a global action. The temperature $T=\Gamma/(k_Bg)$ is positive and increases without bound as we approach the top of the spectrum when $N\ge2$, where the density of states goes to zero, whereas a temperature defined from $k_B\ln g$ would be negative for $U>0$ (see Ref.~\onlinecite{Hilbert2014}); for $N=1$, $g=2\pi/B$ and $T=(B+U)/k_B<2B/k_B$. For two uncoupled species, of $N_1$ and $N_2$ spins, in fields $B_1,B_2$, with Hamiltonians $h_i=-B_i\mathfrak m_i$ and $h=h_1+h_2$, and an assignment with $\avg{h_1}=aU$, $\avg{h_2}=(1-a)U$ for a $C^1$ energy split $a(B_1,B_2,U)$ on an open set $W\subset P$ where $U\neq0$, $|aU|<N_1B_1$ and $|(1-a)U|<N_2B_2$ (products of microcanonical ensembles of the two species realise such assignments), the curvature coefficient $X_1(P_2)-X_2(P_1)$ is $U(B_1\partial_{B_1}a+B_2\partial_{B_2}a+U\partial_Ua)/(B_1B_2)$. It vanishes if and only if $a$ is locally homogeneous of degree zero in $(B_1, B_2, U)$. This holds for the microcanonical split, which, unlike that of Example~\ref{ex:osc}, depends on $U$ because the spectra are bounded, and for degree-zero $a(B_1,B_2)$, as in Example~\ref{ex:osc}.

\section{Discussion}

Table~\ref{tab:dictionary} lists each ingredient of Roberts's construction next to its origin in the microscopic theory.

\begin{table}[h!]
\centering\small
\renewcommand{\arraystretch}{1.28}
\begin{tabular}{>{\raggedright\arraybackslash}p{0.23\textwidth}>{\raggedright\arraybackslash}p{0.21\textwidth}>{\raggedright\arraybackslash}p{0.48\textwidth}}
\toprule
Feature & Roberts's framework & Microscopic explication\\
\midrule
Base $M$ of work configurations & Postulated manifold & Control manifold indexing the symplectic fibres $\F_V$ and Hamiltonians $h_V$ (\ref{G1}--\ref{G2}); no conjugate momenta\\
One-dimensional fibres & Postulated ($\dim P_V=1$) & Energy quotient $P\subset\E/{\sim}$ of shells $\Lc_V(U)$ (Sec.~\ref{sec:classes}); adequate iff admissible preparations with equal $(V,U)$ yield equal mean forces; necessary for a single heat form $\xi$ to define a connection (Cor.~\ref{cor:limits}(c))\\
Semi-basic work $\omega$ & Postulated one-form & Macroscopic values of $-\Fo_i$ on each class: linear, positive, normalised rule $\Rightarrow$ probability measure (Prop.~\ref{prop:riesz}); $\Cc_{\rm can}$-independence $\Leftrightarrow$ $\Psi_t$-invariance (Thm.~\ref{thm:gauge}); absolute continuity and ergodicity select $\mu^\mc_{V,U}$ (Cor.~\ref{cor:mc}, Lemma~\ref{lem:helmholtz})\\
Transversality $\ker\xi\cap\ker\pi_*=\{0\}$ & Postulated condition on $\xi$ & Derived: $\xi=\dd U-\omega$ with $\omega$ semi-basic gives $\xi(\partial_U)=1$ globally on $P$ (Thm.~\ref{thm:roberts}(ii))\\
Closure $\dd(\omega+\xi)=0$ & Postulated (local $U$) & Globally exact: $\omega+\xi=\dd U$ by definition of the fibre coordinate $U$ (Def.~\ref{def:macro}, Thm.~\ref{thm:roberts}(ii))\\
Flatness, $\xi=T\,\dd S$ & Definition of equilibrium & Global exactness $g\,\xi=\dd\Gamma$ for regular microcanonical models via the Helmholtz identity (Lemma~\ref{lem:helmholtz}, Thm.~\ref{thm:roberts}(iii)--(iv)); $S_f=f(\Gamma)$ fixed up to calibration (Lemma~\ref{lem:kinetic}); non-microcanonical invariant assignments can be curved (Prop.~\ref{prop:curv}, Ex.~\ref{ex:osc})\\
$(\R,+)$-action preserving $H$ & Postulated principal structure & Translation $S_f\mapsto S_f+r$ for any $C^1$ surjective $f:(0,\lambda(\F))\to\R$ with $f'>0$ (Thm.~\ref{thm:roberts}(v)); for $S=k_B\ln(\Gamma/\Gamma_\refv)$, rescaling of $\Gamma$, global iff $\lambda(\F)=\infty$ and only local for spins (Sec.~\ref{sec:magnet})\\
Geometric entropy & Possible holonomy when $\pi_1(M)\neq 0$ & Vanishes identically for regular microcanonical mean forces, even when $\E\to M$ has monodromy (Cor.~\ref{cor:topology}, Ex.~\ref{ex:braid}); nonzero values need other sources, such as non-microcanonical assignments or finite-rate processes\\
Second law & Geometric Clausius inequality & Not a theorem of dynamics or bundle geometry; Kelvin's principle follows from Liouville's theorem conditional on passive initial preparation (Assumption~\ref{ass:P}, Thm.~\ref{thm:kelvin}), fails for time-reversed preparations when $\overline W>0$ (Prop.~\ref{prop:loschmidt}), and embeds as $-\int_\Sigma F_\sigma\ge 0$ under slice representation (Prop.~\ref{prop:sign})\\
\bottomrule
\end{tabular}
\caption{Features of Roberts's framework~\cite{RobertsHeatGauge} and their microscopic explication.}\label{tab:dictionary}
\end{table}

Roberts's gauge-theoretic thermodynamics can therefore be derived from Hamiltonian mechanics without the need to postulate an initial probability measure. The construction neatly separates what the microscopic framework provides (the bundle structure and microscopic work--heat split, and, once the microcanonical measure is selected, the macroscopic forms and equilibrium flatness with zero geometric entropy) from the inputs that still have to be supplied: comparison independence, absolute continuity, and ergodicity to select the microcanonical measure; a calibration to fix the entropy scale; and passive initial preparations to ground Kelvin's principle. The disclaimers are equally clear: the treatment is classical (at finite $N$ with fixed particle number), assumes regularity, driven flows, and force tracking where invoked, and provides no dynamical mechanism for relaxation.

Several natural directions are still open. A quantum counterpart, where Hilbert spaces replace the symplectic fibres $\F_V$, should turn the Hamiltonian connections into Berry-type connections and tell us how the gauge structure behaves in the non-classical regime. It would be illuminating to incorporate the Legendre transforms into the bundle picture and see how the connection and its curvature change as we move from one thermodynamic potential to another (for example, from work variables to conjugate forces, or from entropy to temperature). Finally, if we relax the requirement of tracking at finite driving rates, we should be able to get a dissipation metric on $M$ at second order in $\dot V$. At the same time, if we can find a dynamically realisable family of preparations that generates a curved state assignment, it would give a direct operational interpretation of Proposition~\ref{prop:curv}.

\section*{Acknowledgements}
I am grateful to Professor Bryan Roberts for his feedback on this work, for many illuminating discussions, and for his generous time and support. I am also grateful to Professor James Read for his generous time and support. 

\section*{Declarations}
\paragraph{Funding.} This work received no funding.

\paragraph{Competing interests.} The author declares no competing interests.

\paragraph{AI Statement.} AI tools were used in preparing this manuscript: to organise and prepare the \LaTeX{} source and the presentation of the paper, including the typesetting of mathematical expressions; for basic language editing (Grammarly); and to check grammar and improve readability (Claude). All mathematical results, derivations, and proofs are the author's own. The author has reviewed all AI-assisted output and takes full responsibility for the content of the paper, including any errors.

\bibliographystyle{unsrtnat}
\bibliography{refs}
\end{document}